\documentclass[a4paper]{article}

\usepackage[hyphens]{url} 
\usepackage{graphicx}
\usepackage{natbib}  
\usepackage{caption}
\usepackage{algorithm}
\usepackage{algorithmic}
\usepackage{bm}

\usepackage{newfloat}
\usepackage{listings}
\DeclareCaptionStyle{ruled}{labelfont=normalfont,labelsep=colon,strut=off} 
\floatstyle{ruled}
\newfloat{listing}{tb}{lst}{}
\floatname{listing}{Listing}

\usepackage{booktabs}

\usepackage[utf8]{inputenc}
\usepackage[T1]{fontenc}
\usepackage{authblk}

\title{The Cost-Sensitivity of Participatory Budgeting Rules}

\author[1]{Bailey Flanigan}
\author[2]{Jan Maly}
\author[2,3]{Oliviero Nardi}
\author[2]{Felicia Schmidt}

\affil[1]{Massachusetts Institute of Technology}
\affil[2]{Vienna University of Economics and Business}
\affil[3]{Technological University of Vienna}

\date{\today}

\usepackage{tikz}
\usepackage{comment}
\usepackage{subcaption}
\usetikzlibrary{arrows.meta}

\usepackage{amssymb}  
\usepackage{amsmath}  
\usepackage{nicefrac} 
\usepackage{pifont}  
\usepackage[table]{xcolor}  
\usepackage{array} 
\usepackage{amsthm}
\usepackage{cleveref}

\newcommand{\satisfaction}{\mathit{sat}}
\newcommand{\satCost}{\mathit{cost}}
\newcommand{\satCard}{\mathit{card}}

\newcommand{\pbRule}{\mathcal{R}}
\newcommand{\greedy}{{\normalfont\textsc{Greed}}}

\newcommand{\greedySat}[1]{\greedy{}{\normalfont[#1]}}
\newcommand{\greWelCard}{\greedySat{\satCard}}
\newcommand{\greWelCost}{\greedySat{\satCost}}
\newcommand{\mes}{{\normalfont\textsc{MES}}}
\newcommand{\mesSat}[1]{\mes{}{\normalfont[#1]}}
\newcommand{\mesCost}{\mesSat{\satCost}}
\newcommand{\mesCard}{\mesSat{\satCard}}
\newcommand{\seqPhragmen}{{\normalfont\textsc{SeqPhrag}}}

\newcommand{\app}{N}
\newcommand{\voters}{\mathcal{N}}
\newcommand{\projects}{P}
\newcommand{\cost}{c}
\newcommand{\profile}{\boldsymbol{A}}
\newcommand{\budget}{b}
\newcommand{\ballot}{A}

\newcommand{\instancename}{I}
\newcommand{\instance}{\langle \projects,\,\cost,\, \budget \rangle}
\newcommand{\namedinstance}{\instancename=\instance}

\newcommand{\varapp}{\tilde\app}
\newcommand{\varcost}{\tilde\cost}
\newcommand{\varprojects}{\tilde\projects}
\newcommand{\varprofile}{\tilde\profile}
\newcommand{\varsat}{\tilde\satisfaction}

\newcommand{\varinstancename}{\tilde\instancename}
\newcommand{\varinstance}{\langle \projects,\,\varcost,\, \budget \rangle}

\DeclareMathOperator*{\argmin}{arg\,min}

\newcommand{\nats}{\mathbb{N}}
\newcommand{\reals}{\mathbb{R}}
\newcommand{\posReals}{\reals_{>0}}
\newcommand{\nonNegReals}{\reals_{\geq0}}
\newcommand{\avg}{\text{avg}}

\newcommand{\mesAfford}{\rho}

\usepackage{thm-restate}

\newtheorem{theorem}{Theorem}
\newtheorem{proposition}[theorem]{Proposition}
\newtheorem{definition}{Definition}
\newtheorem{remark}{Remark}

\definecolor{softgreen}{RGB}{34,139,34}
\newcommand{\cmark}{\makebox[1em][c]{\textcolor{softgreen}{\checkmark}}}
\newcommand{\cmarkstar}{\makebox[1em][c]{\textcolor{softgreen}{\ensuremath{\checkmark^{\scriptscriptstyle *}}}}}
\newcommand{\xmark}{\makebox[1em][c]{\textcolor{red}{\ding{55}}}}
\newcommand{\bcase}{\makebox[1em][c]{\textcolor{orange}{\ensuremath{\bm{\approx}}}}}

\begin{document}

\maketitle

\begin{abstract}
Many new voting rules have been introduced for participatory budgeting in recent years, promising to make the project selection fairer and more representative. However, changing the voting rule might entail unintended consequences. In particular, empirical observations suggest that proportional voting rules tend to favor cheaper projects relative to majoritarian rules. In this paper, we systematically study this phenomenon by investigating how different voting rules respond to changes in project cost. We formalize cost-sensitivity through a set of monotonicity axioms, which show that rules based on the cost satisfaction function can, in certain cases, exhibit a preference for more expensive projects. For a more fine-grained analysis, we conduct a large-scale computational study of real-world data, uncovering significant differences in the behavior of the voting rules under consideration, that explain why proportional voting rules tend to select more but cheaper projects.
\end{abstract}

\section{Introduction}

Participatory Budgeting (PB) is one of the most prevalent real-world avenues through which citizens can directly decide how public money is spent. Cities use PB to choose among concrete investments in neighborhoods and public services, and increasingly rely on sophisticated voting rules to make these decisions fairer and more representative \citep{cabannes2004participatory,rey2025computational}. However, the choice of rule can reshape the outcome of a PB election in ways that go beyond representation: given the same budget and voter preferences, one rule may fund a few large, ambitious projects, while another may fund many smaller ones. 
Indeed, running different rules on 397 real-world PB instances from Pabulib (\citet{FFP+23}; see Section~\ref{sec:cost-sets} for more details on the data), we see that the mean cost of selected projects differs substantially across rules. Under the standard greedy rule, used in most cities, it amounts to 20\% of the available budget, compared with just 7\% and 8\% under two variants of the Method of Equal Shares (MES), another popular rule; see Appendix~\ref{app:avg_selected_cost} for details.
These differences are practically significant---smaller projects are
easier to implement, while larger ones are more visible.

A natural explanation is that the rules differ in how they trade off a
project's cost against its support: faced with two equally supported
projects, some rules favor the cheaper one. This is the idea formalized by
the axiom of \emph{discount monotonicity} (DM) \citep{talmon2019framework}, which
asks whether a winning project still wins when its cost falls. This type of monotonicity can matter also because it creates cost-setting incentives for proposers: \citet{FaliszewskiJ0L024}
study how proposers should strategically choose costs, and
\citet{boehmer2024evaluation} use the cost reduction a project would need to
win as a measure of its performance. Both again treat a project's cost as
adjustable independently of its support---explicitly so in the case of
\citet{FaliszewskiJ0L024}.

Although reducing cost while holding support fixed is a natural way to measure cost dependence, it is limiting in two ways. First, it renders
the axiom DM uninformative: for our first contribution, \textbf{(\#1)} we show in Section~\ref{sec:DiscMon} that the five
common PB rules we study---two variants of Greedy, two variants of MES, and Sequential Phramgén---are \textit{all} discount monotonic, meaning this axiom is too weak to separate rules whose
outcomes differ as sharply as above. Second, it is weak in a way that does not reflect
practice: \textbf{(\#2)} in Section~\ref{sec:regression}, we find that cost and approvals
are positively associated in 74 of 75 real-world PB instances. This suggests that realistic tendencies to choose cheaper projects, as we saw empirically, are better captured by comparing a larger project with more support and a smaller one with \textit{less}. We therefore
ask:

\begin{quote}
    \textit{How do common PB rules respond when a project's cost and its
    support change together, and what design features drive the
    differences?}
\end{quote}
Our two variants of Greedy and MES differ in their measure of \textit{voter
satisfaction}: cardinal satisfaction ($card$) counts the approved projects a
voter receives, while cost satisfaction ($cost$) sums their costs. This gives
the five rules $\greWelCard$, $\greWelCost$, $\mesCard$, $\mesCost$, and
\seqPhragmen{}. Greedy is widely used globally; MES and Sequential
Phragmén are newer rules that pursue proportionality.

\paragraph{Approach and Contributions.}

Building on our first two contributions above, our next main contribution  is to \textbf{(\#3)} introduce a generalization of DM called \textit{$\alpha$-fixed-worthiness discount monotonicity} ($\alpha$-FWDM). This class of axioms asks whether a winning project remains funded when its cost decreases and its approvals decrease at a corresponding relative rate $\alpha \in [0,1]$ (and thus, $\alpha = 0$ recovers standard DM). 

\textbf{(\#4)} We theoretically characterize which rules satisfy $\alpha$-FWDM for every $\alpha>0$, showing that, unlike standard DM, this axiom sharply distinguishes the rules. In decreasing order of satisfaction, $\greWelCard$ satisfies $\alpha$-FWDM; $\mesCard$ and \seqPhragmen{} sometimes satisfy it and sometimes fail it, depending on how the lost approvals are distributed over voters; and $\greWelCost$ and $\mesCost$ fail it for any such distribution. These results surface two rule design features that drive cost-sensitivity. First, the satisfaction function is a key determinant of how much reducing a project's cost increases its attractiveness, because \textit{card} explicitly rewards lower costs while \textit{cost} does not. Second, because proportional rules depend not only on \textit{how many} supporters a project retains, but also on \textit{which} ones, their behavior depends on how the lost approvals are distributed.

\textbf{(\#5)} Finally, in \Cref{sec:experiments}, we study
these rules on 397 real PB instances from Poland. We
introduce cost acceptance sets, which record the costs at which a project is selected as its cost and support vary together according to $\alpha$. These sets let us move beyond the worst-case theory to examine \textit{how often} reducing a winning project's cost and support causes it to lose, and to compare rules based on whether they fund the same project as cost and support increases.

First, we find that the monotonicity failures documented by the theory differ
substantially in magnitude: under the \textit{cost}-based rules, discounting a
project along with its support causes it to lose for a large share of
projects, while for $\mesCard$ and \seqPhragmen{} such failures are nearly
absent. Second, we compare rules via the Gärdenfors dominance relation on
their cost acceptance sets, which is well-defined even when those sets are not
contiguous. Aggregating this comparison over projects and instances yields a complete, acyclic ordering of the rules by their
tendency to fund higher-cost versions of the same project. Two patterns
emerge: \textit{cost}-based rules fund higher-cost versions than their
\textit{card}-based counterparts whenever $\alpha > 0$, and greedy rules
fund higher-cost versions than proportional rules at intermediate
$\alpha$, where a project's cost grows faster than the supporters paying for
it.

\paragraph{Related Work.}
PB has been studied extensively over the last 10 years \cite{rey2025computational},
with a special emphasis on proportional representation \cite{peters2021proportional,los2022proportional,BFLMP23,Core}.
Recently, more focus has been put on the empirical evaluation of the behavior of different rules \cite{FFP+23,MMP24}.
Cost sensitivity, however, has received only limited attention so far. 
The work most closely related to ours is that of \citet{FaliszewskiJ0L024},
which explores the strategic aspects of cost selection for project proposers.
However, in contrast to our work, it assumes that proposers
can change the cost of a project without changing its popularity, and they do not provide 
any empirical analysis. 

Additionally, \citet{boehmer2024evaluation} propose several measures of project performance, including how much a project would need to decrease its cost to be funded. Due to their focus on project performance, they do not systematically compare voting rules with respect to this measure.

\section{Preliminaries} \label{sec:prelims}

For any $\ell\in\nats$, let $[\ell]=\{1,\,\ldots,\,\ell\}$. A PB \textbf{instance} is a triple $\namedinstance$ where $\projects=\{p_1,\,\ldots,\,p_m\}$ is a set of projects, $\cost\colon\projects\rightarrow\posReals$ is the cost function and $\budget\in\posReals$ is the budget. We assume that $\cost(p)\leq\budget$ for all $p\in\projects$. Slightly abusing notation, we write the cost of a set of projects $S\subseteq\projects$ as $\cost(S)=\sum_{p\in S}\cost(p)$. A budget \textbf{allocation} is then any subset of projects $\pi\subseteq\projects$ that is \emph{feasible}---that is, $\cost(\pi)\leq\budget$. An allocation $\pi$ is \textit{exhaustive} if we cannot select any more projects, i.e., if $\cost(\pi\cup\{p\})>\budget$ holds for all $p\in\projects\setminus\pi$.

An approval ballot $\emptyset \subset A \subseteq P$ is a set of approved projects. Letting $\voters=[n]$ be the set of voters, a preference \textbf{profile} is a vector of approval ballots $\profile=(\ballot_1,\,\ldots,\,\ballot_n)$. We let $\app(p)=\{i\in\voters\colon p\in\ballot_i\}$ be the set of voters that approve project $p \in P$. 

An election is performed via a \textbf{voting rule} $\pbRule{}$, which is any procedure that takes in an instance $\instancename$ and a profile $\profile$, and outputs a budget allocation, i.e., $\pbRule(\instancename,\profile)\subseteq\projects$.\footnote{Note that most rules used in practice need to be paired with a tie-breaking method to select a budget allocation when multiple ones are equally desirable.} A voting rule is \emph{exhaustive} if it returns an exhaustive allocation for all instances and profiles. 

Voting rules often take a notion of voter satisfaction as a parameter,
called a \textbf{satisfaction function}. Fixing an instance $I$, a satisfaction function
$\satisfaction\colon 2^\projects\to\nonNegReals$ assigns a value to
each set of projects $S\subseteq\projects$. 
Under an
allocation $\pi$, voter $i$ receives satisfaction
$\satisfaction(\pi\cap\ballot_i)$, where $\pi\cap\ballot_i$ is the set
of funded projects that voter $i$ approves. We consider two widely-adopted satisfaction functions: $\satCost(S):=\cost(S)$ and $\satCard(S):=|S|$ respectively describe satisfaction according to the \textit{cost} and \textit{number} of projects a voter approves.
Let $\pbRule[\satisfaction]$ indicate the rule $\pbRule$ parametrized by $\satisfaction$. We refer the reader to the survey of \citet{rey2025computational} for other satisfaction functions.

\paragraph{Voting Rules}

We study three common PB voting rules $\pbRule$. First, \textit{greedy} rules $\greedySat{\satisfaction}$ approximate total satisfaction with respect to $\satisfaction \in \{\textit{card, cost}\}$.

\begin{definition}[\textbf{Greedy}]
	$\greWelCost$ constructs a budget allocation $\pi$ (initially empty) iteratively by considering projects in decreasing order of $|\app(p)|$ (ties are broken alphabetically). When $p$ is considered, it is added to $\pi$ if $\cost(\pi\cup\{p\})\leq\budget$. The rule terminates when all projects have been considered.

    $\greWelCard$ operates analogously, but projects are instead considered in decreasing order of $\nicefrac{|\app(p)|}{\cost(p)}$.
\end{definition}

We additionally consider two rules that aim at achieving proportional representation: \textit{Sequential Phragmén} and \textit{MES}.

\begin{definition}[\textbf{Sequential Phragmén}]
    \seqPhragmen{} constructs a budget allocation $\pi$ (initially empty) iteratively as follows.
    Each voter $i\in\voters$ is associated with a load $\ell_i: 2^\projects \rightarrow \nonNegReals$, initialized as $\ell_i(\emptyset) = 0$.
    At each round, the maximum load for selecting project $p \in \projects \setminus \pi$ given the partial allocation $\pi$ is
    $\ell^\star(\pi, p) = \nicefrac{(\cost(p) + \sum_{i \in \app(p)}\ell_i(\pi))}{|\app(p)|}$.
    Let $S = \argmin_{p \in \projects \setminus \pi} \ell^\star(\pi, p)$. If $\cost(\pi \cup \{p\}) > \budget$ for some $p \in S$, the rule halts and outputs $\pi$.
    Otherwise, it selects some project $p^\star  \in S$ (via alphabetical tie-breaking), sets $\pi$ to $\pi\cup\{p^\star\}$ and updates the loads of all $i\in\voters$ as
    $\ell_i(\pi \cup \{p^\star\}) = \ell^\star(\pi, p^\star)$ if  $i \in \app(p^\star)$ and $\ell_i(\pi \cup \{p^\star\}) = \ell_i(\pi)$ otherwise. Then it continues to the next round.
\end{definition}

\begin{definition}[\textbf{Method of Equal Shares (MES)}]
    Given a satisfaction function $\satisfaction$, $\mesSat{\satisfaction}$ constructs a budget allocation $\pi$ (initially empty) iteratively as follows.
    
    Each $i\in\voters$ is associated with a load $\ell_i: 2^\projects \rightarrow \nonNegReals$, initialized as $\ell_i(\emptyset) = 0$. At each round, given $\mesAfford\in\nonNegReals$, the $\mesAfford$-contribution of $i\in\voters$ for buying $p\in\projects\setminus\pi$ is
	$\gamma_i(\pi, \mesAfford, p)=\min\left(\nicefrac{\budget}{n} - \ell_i(\pi), \mesAfford \cdot \satisfaction(\ballot_i\cap\{p\})\right)$. 
    We say that $p\in\projects\setminus\pi$ is $\mesAfford$-affordable if
    $\Sigma_{i \in \voters} \gamma_i(\pi, \mesAfford, p) \geq \cost(p)$.
    If for every $\mesAfford\in\nonNegReals$ no project is $\mesAfford$-affordable, the rule halts and outputs $\pi$. Otherwise, it selects (via alphabetical tie-breaking) some $p^\star \in \projects \setminus \pi$ that is $\mesAfford^\star$-affordable, where $\mesAfford^\star$ is the smallest $\mesAfford\in\nonNegReals$ such that at least one $p\in\projects\setminus\pi$ is $\mesAfford$-affordable. 
    Then, it updates the loads as $\ell_i(\pi \cup \{p\}) = \ell_i(\pi) + \gamma_i(\pi, \mesAfford, p)$, sets $\pi$ to $\pi \cup \{p\}$, and continues to the next round.
\end{definition}

While the greedy rules are exhaustive, $\seqPhragmen$ and $\mesSat{\satisfaction}$ are not. Hence, they are typically paired with a \emph{completion method} to complete the allocation to an exhaustive one~\cite{FFP+23}. We do not consider completion methods in order to study rules' core behavior.

\section{Warm-Up: Discount Monotonicity}\label{sec:DiscMon}

We first examine the main existing axiom that aims to capture the behavior 
of rules under changes in project cost:
Discount monotonicity, proposed by \citet{talmon2019framework}. This axiom asks, \textit{if we keep the project's quality the same but decrease its cost, is it more desirable?}

\begin{definition}[\textbf{Discount Monotonicity (DM)}]\label{def:discountMono}
	$\pbRule$ is \emph{discount monotonic} if, for any profile~$\profile$ and instances $\namedinstance$ and $\varinstancename = \varinstance$ such that for some $p^\star \in \projects$ we have $\varcost(p^\star) < \cost(p^\star)$ and $\varcost(p)=\cost(p)$ for all $p \in \projects \setminus \{p^\star\}$, if $p^\star \in \pbRule(\instancename,\profile)$ then $p^\star \in \pbRule(\varinstancename,\profile)$.
\end{definition}

One can interpret a failure of DM as a preference for more expensive projects, as there are cases in which making a project more expensive---while keeping all else equal---increases its chances of winning.

We show that all rules we consider satisfy DM. The result of $\greWelCard$ was known \cite{talmon2019framework}.

\begin{restatable}{theorem}{allDM}[\textbf{DM}]\label{thm:DM}
   \cmarkstar $\greWelCard$, \cmark $\greWelCost$, \cmark $\mesCard$, \cmark $\mesCost$, and \cmark \seqPhragmen{} satisfy DM.\footnote{\citet{talmon2019framework} claimed that $\greWelCost$ fails
    DM. We show that it actually satisfies it. In particular, their counterexample relied on a
    cost-dependent tie-breaking rule.}
\end{restatable}
    For  MES, our proof more generally shows that $\mesSat{\satisfaction}$
    satisfies DM whenever $\satisfaction$ satisfies basic regularity assumptions and $\cost(p)<\cost(p')
        \implies
        \nicefrac{\satisfaction(\{p\})}{\cost(p)}
        \geq
        \nicefrac{\satisfaction(\{p'\})}{\cost(p')}$.

Although MES satisfies DM, adding completion methods can cause violations: in Appendix~\ref{app:additional-results}, we show that $\mesCost$ plus standard Add1 completion, as used in practice \cite{FFP+23,peters_skowron_equalshares}, can fail DM.

\section{Empirically, Costs and Approvals Co-Vary}
\label{sec:regression}

Theorem \ref{thm:DM} shows that DM is too weak to distinguish between our rules. Furthermore, it seems unrealistic: it allows project cost to decrease ``for free'', i.e., with no impact on project \textit{approvals}. This would mean that a project's cost can be reduced without reducing its scope or the quality of the implementation.
As cities usually ensure that all proposed projects use their allocated money efficiently
\citep{cabannes2004participatory}, it seems more likely that cost and approvals might be positively correlated, i.e., lower-cost projects would have lower or narrower impact, and thus fewer approvals.

We now demonstrate that such a positive relationship holds on real-world PB data from Pabulib\footnote{See \url{pabulib.org}.} \cite{FFP+23}. We examine this correlation on $75$ PB instances from Poland, restricted to instances with at least 50 projects and in which there is sufficient variation in project costs.\footnote{We eliminate 13 instances where, due to institutional artifacts, either all projects have almost identical costs or ballots with low approval caps mechanically suppress variance. In Appendix~\ref{app:regression}, we define this elimination criteria formally, and we show that the story remains the same when instances are not filtered on project number or project cost variation.}

Within each instance, we use RANSAC \cite{ransac} to robustly estimate a linear regression model between projects' costs %(horizontal axis, normalized by budget limit)
against their numbers of approvals. % (vertical axis, normalized by number of voters).
This means that slopes $< 1$ indicate that a 1-unit increase in cost leads to a $<1$-unit increase in approvals. We use RANSAC because the data contains some projects with very low approvals regardless of cost (these projects are effectively non-contenders), as well as an outsized frequency of cheaper projects. RANSAC hyperparameters and a more in-depth discussion can be found in Appendix~\ref{app:regression}.

We find a positive estimated slope in 74 of 75 instances, providing consistent sign-based evidence for a positive cost–approval association. Slope magnitudes vary substantially, ranging relatively smoothly between -0.09 and 2. 

\begin{figure}[t]
    \centering
    \includegraphics[width=0.8\linewidth]{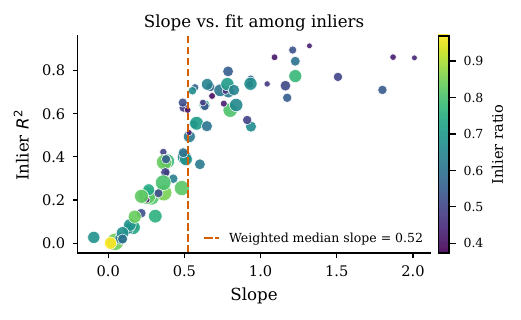}
    \caption{Overview of calculated RANSAC slopes, marker size = \# inliers, color = inlier ratio.}
    \label{fig:ransac_summary}
\end{figure}

Beyond sign, we classify instances by slope, inlier $R^2$, and inlier ratio (\# inliers/$m$) using a median split (Figure~\ref{fig:ransac_summary}): 16.0\% show a strong, broadly-supported relationship; 30.7\% a strong but localized one; 4.0\% are untrustworthy; and 49.3\% fall below the median slope. As these thresholds are sample-relative rather than absolute, this indicates the positive association is directionally robust but concentrated in a subset of projects for much of the sample.

\begin{remark} \label{rem:median}
    The weighted median slope across these 75 instances is $\alpha = 0.52$, where weights are proportional to number of inliers identified by RANSAC. We will use this as our ``realistic'' $\alpha$ value in our experiments in \Cref{sec:experiments}.
\end{remark}

\section{Fixed-Worthiness Discount Monotonicity} \label{sec:fwdm}
Our empirical findings show that, among projects that are contenders, cost is positively associated with popularity. This motivates a stronger notion of monotonicity that asks: \textit{If we decrease a project's cost \textbf{and its approvals accordingly}, is it more desirable?} This is a stronger (and arguably more realistic) notion of cost bias.

We capture this with a generalization of DM---an axiom class called \textit{fixed-worthiness discount monotonicity (FWDM).} This class of axioms is parametrized by $\alpha\in[0,1]$, which
determines how strongly a project's approvals decrease with its cost:

\begin{definition}[\textbf{$\boldsymbol{\alpha}$-FWDM}]\label{def:fw-mon}
    Let $\alpha\in[0, 1]$. Fix two instances $\namedinstance$, $\varinstancename=\langle \projects,\,\varcost,\, \budget \rangle$, profiles $\profile$, $\varprofile$, and a project $p^\star\in\projects$ such that $\varcost(p^\star)<\cost(p^\star)$, $\varapp(p^\star)\subseteq\app(p^\star)$, and
     \[
        \frac{|\varapp(p^\star)|-|\app(p^\star)|}
             {|\app(p^\star)|}
        =
        \alpha\cdot
        \frac{\varcost(p^\star)-\cost(p^\star)}
             {\cost(p^\star)}.
    \]
   Let $\varcost(p)=\cost(p)$ and $\varapp(p)=\app(p)$ for all $p\in\projects\setminus\{p^\star\}$. Rule
    $\pbRule$ \textbf{satisfies $\alpha$-FWDM} iff $p^\star\in \pbRule(\instancename,\profile) \implies p^\star \in \pbRule(\varinstancename,\varprofile)$.
\end{definition}

When $\alpha=0$, approvals remain fixed, recovering standard DM; when $\alpha=1$, approvals and cost change
proportionally, holding the project's \emph{worthiness}---its
approval-to-cost ratio $\nicefrac{|\app(p)|}{\cost(p)}$---fixed.
Intermediate values interpolate between these two cases, where worthiness strictly increases under
discounting for every $\alpha<1$.

In words, $\alpha$ determines the proportional relationship between percent changes in cost and approvals. E.g., to satisfy $0.5$-FWDM, cheapening a winning project by $50\%$ and dropping $25\%$ of its support should not cause it to lose. Note that not every decrease in cost is admissible under this definition, as the corresponding number of approvals must be an integer.

In Definition~\ref{def:fw-mon}, for a given cost decrease $c(p) \to \tilde{c}(p)$, there exist many ways to distribute the lost approvals, i.e., multiple possible $\varprofile(p)$. In the \textbf{worst-case} version, as defined above, the axiom must hold for \textit{any} such $\varprofile$. To paint a richer picture, we will also analyze the \textbf{best-case} formulation, which requires the existence of \textit{some} $\varprofile$ for which $\alpha$-FWDM is satisfied (i.e., $p^\star$ gets selected). When a rule fails the axiom in the worst-case but satisfies it in the best case, this indicates that whether a project remains viable \textit{depends on how lost approvals are distributed.} Note that the outcome of greedy rules depends only on the number of approvals, so both formulations coincide for them.

We know from \Cref{thm:DM} that all rules satisfy $\alpha$-FWDM for $\alpha=0$. However, we find that as soon as the axiom is strengthened to $\alpha > 0$, $\alpha$-FWDM distinguishes the rules. Interestingly, we find that the classification is uniform over
$\alpha\in(0,1]$, indicating that the qualitative break occurs at $\alpha=0$:
allowing support to respond to cost \textit{at all} reveals
differences that standard DM cannot detect.

\begin{restatable}{theorem}{allAlphaFWDM}[$\alpha$-\textbf{FWDM}]\label{thm:alphaFWDM}
For $\alpha\in(0, 1]$, 
    \begin{itemize}
        \item[\cmark] $\greWelCard$ satisfies $\alpha$-FWDM.
        \item[$\bcase$] $\mesCard$ and \seqPhragmen{} fail $\alpha$-FWDM in the worst case, but satisfy it in the best case.
        \item[\xmark] $\greWelCost$ and $\mesCost$ fail $\alpha$-FWDM even in the best case.
    \end{itemize}
\end{restatable}
\begin{proof}[Proof Sketch]
    The full proof is in Appendix \ref{app:omitted-proofs}. For the two Greedy rules, the result follows from how the
    $\alpha$-FWDM transformation changes their ordering scores.
    $\greWelCard$ orders projects by approval-to-cost ratio; since this ratio weakly increases for the discounted
    project, it must remain selected. By contrast, $\greWelCost$ orders
    projects by approvals alone, so we can find an instance where the discounted project falls in the ordering and is not selected.

    The counterexample for $\mesCost$ uses a related ranking reversal.
    In the first round, among projects that their supporters can
    collectively afford, $\mesCost$ selects a project with the largest
    number of approvals. We construct two such
    projects so that, after the winning project loses approvals, the
    other is selected first and leaves insufficient budget for the
    discounted project. This argument is independent of which
    supporters are lost, proving failure even in the best case.

    The more technically intricate results concern $\mesCard$ and
    $\seqPhragmen$, because their choices depend on supporters' loads
    from earlier rounds. For the worst-case results, we construct an
    instance with many small projects and one larger project
    $p^\star$. Initially, $p^\star$ has a supporter with sufficient
    remaining budget to keep it viable; if precisely this supporter is
    lost, the other supporters fund the small projects first and
    $p^\star$ is no longer selected.

    For the best case, let $r$ be the round in which
    $p^\star$ was originally selected, and remove the required number
    of supporters with the largest loads at that round. We couple the
    original and modified runs of the rules: unless $p^\star$ is selected
    earlier, both runs select the same other projects through
    round $r$. For $\mesCard$, removing the supporters with the least
    remaining budget weakly increases the average contribution among
    the others, which is enough to cover the reduced cost. For
    $\seqPhragmen$, removing the largest loads weakly decreases the
    supporters' average load, while $\alpha$-FWDM weakly decreases the
    project's cost per supporter. Thus, the project's selection score
    cannot worsen, and it is selected by round $r$.
\end{proof}

This demonstrates a fundamental dependence on the satisfaction function: \textit{cost}-based rules fail $\alpha$-FWDM because they care only about approvals, which decrease; in contrast, \textit{card}-based rules reward lower costs. It turns out that this reward is always sufficient to compensate for lost approvals under $\greWelCard$, whose satisfaction of this substantial strengthening of DM demonstrates its strong preference for cheaper projects. This reward for lower costs is not \textit{always} sufficient for $\mesCard$ and Sequential Phragm\'en,  where the outcome also depends on
\emph{which} supporters are lost. Conceptually, this is because these are proportional rules, and so \textit{which} voters approve what projects, rather than just how many, affects the behavior of the rule.
\footnote{In Appendix~\ref{sec:split-mon}, we also consider another standard notion of monotonicity, \textit{splitting monotonicity} \citep{talmon2019framework}, and introduce its fixed-worthiness variant (analogous to $1$-FWDM). The results are comparable to $\alpha$-FWDM.}

\section{Empirics: FWDM in Practice} \label{sec:experiments}

We have seen in the introduction that, in practice, MES selects cheaper projects on average than
$\greWelCost$.  Similarly, $\satCost$-based rules select more expensive projects than $\satCard$-based ones on average (see Appendix~\ref{app:avg_selected_cost}). However, as we
have seen in Section~\ref{sec:regression}, approvals and costs are linked. This raises a crucial question:
\textit{Do we actually observe a tendency of greedy rules/$\satCost$-based rules to select
more expensive projects or a tendency to select more popular projects?}

To untangle the two, we have to consider the behavior of rules at different $\alpha$ values.
Our theoretical guarantees are too coarse for this: they distinguish only best-and worst-case choices of lost supporters, under which there are no theoretical differences across $\alpha \in (0,1]$. Experimental evaluation allows us to instead
sample which supporters are lost, giving an average-case analysis
between these two extremes. We find that in the average case, voting rules' individual and relative behavior does vary across $\alpha \in (0,1]$, as support becomes more responsive to cost.

\subsection{Experimental Setup and Cost Acceptance Sets}
\label{sec:cost-sets}

\textbf{Data and statistical approach.} Our analysis includes all $397$ instances from Poland that use approval ballots. We focus specifically on Poland, as it is the only country for which enough data for a principled statistical analysis is available. This data covers cases in 10 of Poland's 22 largest cities, all with populations larger than 150,000 inhabitants.

Because whether a project is chosen depends on the entire PB instance, we treat instances---rather than projects---as the units of analysis. Our general approach will therefore be to manually cluster at the level of instances: when testing whether a given outcome is different across two rules $\pbRule_1$ and $\pbRule_2$, we will first compute a \textit{within-instance} statistic $Y(I,\pbRule_1,\pbRule_2)$ for each $I$ in the set of instances $\mathbf{I}$ describing how differently the two rules $\pbRule_1$ and $\pbRule_2$ behave \textit{on average over projects in instance $\instancename$}. We instantiate $Y(\instancename,\pbRule_1,\pbRule_2)$ in various ways throughout the analysis. We then estimate
\[\hat{\mu} = \frac{1}{|\mathbf{I}|} \sum_{\instancename \in \mathbf{I}} Y(\instancename,\pbRule_1,\pbRule_2),\]
and use a one-sided $t$-test to test whether the population mean is statistically larger than~0,
treating instances as independent observations.\footnote{From private communication, we know that the PB instances featured on Pabulib were included based
on practical considerations having no relation to the instance in question, e.g. the responsiveness of a specific
city administrator. Our inference therefore treats the observed instances as
the sampling units, while recognizing that they are not a formally
random sample of all PB instances.} Details on our methods and underlying assumptions are deferred to Appendix~\ref{app:stats-details}, and code and data are available under \url{https://github.com/jan-maly/cost-sensitivity}.

\paragraph{\textbf{Choice of $\alpha$.}} We will analyze $\alpha$-FWDM under four choices of $\alpha$: $\alpha = 0$, corresponding to DM; $\alpha = 0.1$, close to DM;  $\alpha = 0.52$, the empirically derived $\alpha$ from \Cref{rem:median}; and $\alpha=1$, where approvals and costs decrease commensurately. 

\paragraph{\textbf{Cost Acceptance Sets.}}
To compare the cost-dependencies of rules, we define the \textit{fixed-worthiness cost acceptance sets}. For an instance $I$, profile $\profile$, rule $\pbRule$, and $\alpha$, a cost acceptance set for a project $p$ consists of all costs at which $p$ would be funded, assuming $p$'s approvals vary with its cost as prescribed by
$\alpha$, and all else is held fixed.

Characterizing the full set of costs that would see $p$ funded is infeasible. Therefore, we focus on an instance-dependent set $\mathcal{C}$ of possible costs, and we check which among those would imply the selection of $p$. In particular, to construct $\mathcal{C}$, we choose $50$ evenly-spaced positive price points such that the corresponding number of approvals (as per \Cref{def:fw-mon}) is an integer and does not exceed $n$. That is, for a cost $\ell\in\mathcal{C}$:
\[|\app^\ell(p)| = \frac{\ell}{\cost(p)}|\app(p)| \cdot \alpha + (1-\alpha)|\app(p)|\le n.\]
For $\alpha=0$, approvals do not change and we simply choose 50 evenly-spaced price points.

Having established this, we define cost acceptance sets formally. Given $I$, $\profile$, $\pbRule$, and $\mathcal{C}$, the \textit{$\alpha$-fixed worthiness cost acceptance set} for project $p$ is the set of costs $\ell \in \mathcal{C}$ at which $p$ would be selected by $\pbRule(I^\ell,\profile^\ell)$, where $I^\ell=\langle \projects,\,\cost^\ell,\, \budget \rangle$, $c^\ell(p) = \ell$, and $c^\ell(p') = c(p')$ for all $p' \in P \setminus \{p\}$. Moreover, $\profile^\ell$ is the corresponding modified profile, which is altered randomly. Profile $\profile^\ell$ differs from $\profile$ only in $\app^\ell(p)$, which has size $|\app^\ell(p)|$ and is a uniformly sampled subset of $\app(p)$ if $|\app^\ell(p)| \le |\app(p)|$;
otherwise, it is the union of $\app(p)$ with a uniformly sampled subset of $\voters \setminus \app(p)$. These subsets are drawn for each cost in $\mathcal{C}$, making all draws across instances, projects and costs independent.

Hence, the $\alpha$-fixed worthiness cost acceptance set is $\mathcal{C}^{\alpha}_{I,\profile,\pbRule}(p) := \{\ell \in \mathcal{C} \colon p \in \pbRule(I^\ell,\profile^\ell)\}$.
Since $\profile^\ell$ is a random variable, so is $\mathcal{C}^{\alpha}_{I,\profile,\pbRule}(p)$, making this an average-case notion rather than the worst-case notion we studied theoretically. With a slight abuse of notation, we will write $\mathcal{C}^{\alpha}_{\pbRule}(p)$ where $I,\profile$ are clear from context.

Given the large number of instances considered in our experiments, recomputing a rule $|\mathcal{C}|$-times to establish the cost acceptance set of a project would not be feasible. Thus, we use Algorithm \ref{alg:phantoms}, which determines $\mathcal{C}^{\alpha}_{\pbRule}(p)$ by running the rule only once with $|\mathcal{C}|$-many copies of $p$ (Appendix~\ref{app:phantoms}).

\def\arraystretch{1.5}
\def\cca#1{\cellcolor{red!#1!yellow}\ifnum #1>20\color{white}\fi}
\begin{table}
\centering
\begin{tabular}{lccccc}
\toprule
& \multicolumn{2}{c}{$\greedy$} & \multicolumn{2}{c}{$\mes$} & $\seqPhragmen$ \\
[-0.6ex]
\cmidrule(lr){2-3}\cmidrule(lr){4-5}\cmidrule(lr){6-6}
& $\satCost$ & $\satCard$ & $\satCost$ & $\satCard$ & -- \\
[-0.6ex]
\midrule
$\alpha = 1$ &\cca{85} 0.85  &     \cca{0} 0.00      &    \cca{52} 0.52   &  \cca{13} 0.13   &      \cca{10} 0.10       \\
$\alpha = 0.52$ &\cca{70} 0.70  &     \cca{0} 0.00      &    \cca{24} 0.24   &  \cca{07} 0.07   &      \cca{02} 0.02       \\
$\alpha = 0.1$ &\cca{34} 0.34 & \cca{0} 0.00 & \cca{15} 0.15 & \cca{7} 0.07 & \cca{0} 0.00 \\
\bottomrule
\end{tabular}
\caption{Mean number of non-monotonicities.}
\label{tab:non-mon}
\end{table}

\subsection{Counting Empirical FWDM Violations}\label{sec:exp-fix-worth}

Satisfying $\alpha$-FWDM for a given $\alpha$ implies that the cost acceptance set has no ``gaps'', i.e., $\ell \in \mathcal{C}^{\alpha}_{\pbRule}(p)$ implies $\ell^* \in \mathcal{C}^{\alpha}_{\pbRule}(p)$ for all $\ell^* \leq \ell$.
Thus, we can count the number of gaps in the cost acceptance sets of a rule to empirically measure \textit{how often the rule violates $\alpha$-FWDM} and thus how predictable its behavior is to project proposers. Formally, for a strictly decreasing enumeration $\ell_1 > \ell_2 > \dots > \ell_{50}$ of $\mathcal{C}$, we count the number of pairs  $(\ell_i, \ell_{i+1})$ such that $\ell_i \in \mathcal{C}^{\alpha}_{\pbRule}(p)$ and $\ell_{i+1} \not \in \mathcal{C}^{\alpha}_{\pbRule}(p)$ (minus 1, since we are counting gaps). 
We denote this quantity for project $p$ in $I$, $\profile$, for $\pbRule$ as $\overline{m}_{\pbRule}(p)$, implicitly dropping all other fixed components. Figure~\ref{fig:non_mon_grabowek-small} in Appendix~\ref{sec:plots}, illustrates cost acceptance set gaps in practice.

In Table~\ref{tab:non-mon} we report the average number of gaps for each $\alpha \in \{0.1,0.52,1\}$  and each rule $\pbRule$. Table entries are the average number of gaps, first within and then across instances, i.e., $\avg_{\instancename \in \mathbf{I}}(\avg_{p \in P}(\overline{m}_{\pbRule}(p)))$. To test whether the difference between any pair of rules $\pbRule_1,\pbRule_2$ are statistically significant, we apply our statistical approach described above with $Y(\instancename,\pbRule_1,\pbRule_2):= \avg_{p \in P}(\overline{m}_{\pbRule_1}(p))- \avg_{p \in P}(\overline{m}_{\pbRule_2}(p))$.
This analysis shows that all pairwise rule comparisons (for every $\alpha$) are significant at significance level $5\%$.

With randomly drawn approval adjustments, we see that the story remains consistent with \Cref{thm:alphaFWDM}: both $\satCost$-based rules are categorically less monotonic than their \textit{card}-based counterparts, and $\mesCard$ and $\seqPhragmen$ are only mildly non-monotonic. As expected, $\greWelCard$ shows no gaps, since it satisfies $\alpha$-FWDM. We also observe that, maybe surprisingly, $\greWelCost$ is on average much less monotonic than $\mesCost$.

\subsection{Relative Cost Bias Across Rules}\label{sec:exp-set-dom}

Our previous results showed that there are frequent violations of monotonicity, for some rules more than others. This tells us about a rule's \textit{reliability} in responding positively to decreased costs. However, this does not tell us  whether certain rules generally tend to choose cheaper projects than others. For notions of cost sensitivity where monotonicity holds (e.g., DM), a natural way to check this would be to look at the maximal elements of the corresponding cost acceptance sets across two rules. However, this statistic is not interpretable for notions where monotonicity fails (e.g., $\alpha$-FWDM). Instead, we use the well-known Gärdenfors' extension to compare cost acceptance sets, which was 
introduced by \citet{gardenfors1976manipulation} in the context of strategic manipulation. 
This notion is conservative, saying that one set dominates another only in obvious 
cases, while still being able to deal with overlapping sets (in contrast to, e.g., Kelly's extension \cite{Kelly77}).

\begin{definition}[Gärdenfors' Extension]
Let $X$ be a set and $<$ a linear order on $X$. Then we say for $A,B \subseteq X$
that $A$ is dominated by $B$, written $A \vartriangleleft B$, iff one of the following holds:
\upshape{\textbf{1.}}~$A \subset B$ and $a < b$ for all $a \in A$ and $b \in B \setminus A$.
\upshape{\textbf{2.}}~$B \subset A$ and $a < b$ for all $a \in A\setminus B$ and $b \in B$.
\upshape{\textbf{3.}}~Neither $A \subset B$ nor $B \subset A$ and $a < b$ for all $a \in A\setminus B$ and $b \in B\setminus A$.
\end{definition}

\subsubsection{Frequency of Dominance}

\definecolor{domA}{HTML}{6BAED6}
\definecolor{domB}{HTML}{4292C6}
\definecolor{domC}{HTML}{2171B5}
\definecolor{domD}{HTML}{08519C}
\definecolor{domE}{HTML}{08306B}

\newcommand{\domlegend}{%
  \begin{scope}[font=\small]
    \draw[domA, line width=1.0pt] (0,0)    -- ++(0.5,0) node[right]{$\le 0.10$};
    \draw[domB, line width=1.6pt] (2.1,0)  -- ++(0.5,0) node[right]{$0.10$--$0.25$};
    \draw[domC, line width=2.2pt] (4.6,0)  -- ++(0.5,0) node[right]{$0.25$--$0.45$};
    \draw[domD, line width=2.8pt] (7.1,0)  -- ++(0.5,0) node[right]{$0.45$--$0.65$};
    \draw[domE, line width=3.4pt] (9.6,0)  -- ++(0.5,0) node[right]{$>0.65$};
  \end{scope}}

\tikzset{
  rule/.style={draw, rounded corners=3pt, minimum width=28mm, minimum height=8mm,
               inner sep=2pt, font=\LARGE, fill=black!4},
  spine/.style={->, >={Stealth[length=3.0mm]}},
  lbl/.style={font=\large, inner sep=1.5pt},
}

\begin{figure}[t]
\centering

\begin{tikzpicture}
  \domlegend
\end{tikzpicture}

\vspace{4pt}
\begin{subfigure}[b]{0.4\textwidth}
\centering
\resizebox{\textwidth}{!}{%
\begin{tikzpicture}[y=-2.0cm]
  \node[rule] (m1) at (0,0) {$\greWelCard$};
  \node[rule] (m2) at (0,1) {$\seqPhragmen$};
  \node[rule] (m3) at (0,2) {$\mesCard$};
  \node[rule] (m4) at (0,3) {$\mesCost$};
  \node[rule] (m5) at (0,4) {$\greWelCost$};

  \draw[spine, domB, line width=1.6pt] (m1) -- node[lbl,left]{\shortstack{0.21\\(0.51)}} (m2);
  \draw[spine, domE, line width=3.4pt] (m2) -- node[lbl,left]{\shortstack{0.78\\(0.21)}} (m3);
  \draw[spine, domB, line width=1.6pt] (m3) -- node[lbl,left]{\shortstack{0.11\\(0.39)}} (m4);
  \draw[spine, domB, line width=1.6pt] (m4) -- node[lbl,left]{\shortstack{0.17\\(0.19)}} (m5);

  \draw[spine, domE, line width=3.4pt] (m1.east) to[out=0,in=0,looseness=1.3] node[lbl,right]{\shortstack{0.79\\(0.19)}} (m3.east);
  \draw[spine, domE, line width=3.4pt] (m2.east) to[out=0,in=0,looseness=1.3] node[lbl,right]{\shortstack{0.72\\(0.17)}} (m4.east);
  \draw[spine, domB, line width=1.6pt] (m3.east) to[out=0,in=0,looseness=1.3] node[lbl,right]{\shortstack{0.20\\(0.14)}} (m5.east);
  \draw[spine, domE, line width=3.4pt] (m1.east) to[out=0,in=0,looseness=1.75] node[lbl,right]{\shortstack{0.72\\(0.17)}} (m4.east);
  \draw[spine, domC, line width=2.2pt] (m2.east) to[out=0,in=0,looseness=1.75] node[lbl,right]{\shortstack{0.39\\(0.17)}} (m5.east);
  \draw[spine, domC, line width=2.2pt] (m1.east) to[out=0,in=0,looseness=2.2] node[lbl,right]{\shortstack{0.42\\(0.17)}} (m5.east);
\end{tikzpicture}}
\caption{$\alpha=0$ (DM)}
\label{fig:domC}
\end{subfigure}
\hfill
\begin{subfigure}[b]{0.4\textwidth}
\centering
\resizebox{\textwidth}{!}{%
\begin{tikzpicture}[y=-2.0cm]
  \node[rule] (n1) at (0,0) {$\greWelCost$};
  \node[rule] (n2) at (0,1) {$\greWelCard$};
  \node[rule] (n3) at (0,2) {$\seqPhragmen$};
  \node[rule] (n4) at (0,3) {$\mesCost$};
  \node[rule] (n5) at (0,4) {$\mesCard$};

  \draw[spine, domC, line width=2.2pt] (n1) -- node[lbl,left]{\shortstack{0.30\\(0.22)}} (n2);
  \draw[spine, domA, line width=1.0pt] (n2) -- node[lbl,left]{\shortstack{0.06\\(0.72)}} (n3);
  \draw[spine, domB, line width=1.6pt] (n3) -- node[lbl,left]{\shortstack{0.22\\(0.38)}} (n4);
  \draw[spine, domB, line width=1.6pt] (n4) -- node[lbl,left]{\shortstack{0.23\\(0.61)}} (n5);

  \draw[spine, domC, line width=2.2pt] (n1.east) to[out=0,in=0,looseness=1.3] node[lbl,right]{\shortstack{0.32\\(0.23)}} (n3.east);
  \draw[spine, domB, line width=1.6pt] (n2.east) to[out=0,in=0,looseness=1.3] node[lbl,right]{\shortstack{0.25\\(0.33)}} (n4.east);
  \draw[spine, domD, line width=2.8pt] (n3.east) to[out=0,in=0,looseness=1.3] node[lbl,right]{\shortstack{0.58\\(0.41)}} (n5.east);
  \draw[spine, domC, line width=2.2pt] (n1.east) to[out=0,in=0,looseness=1.75] node[lbl,right]{\shortstack{0.33\\(0.38)}} (n4.east);
  \draw[spine, domD, line width=2.8pt] (n2.east) to[out=0,in=0,looseness=1.75] node[lbl,right]{\shortstack{0.60\\(0.36)}} (n5.east);
  \draw[spine, domC, line width=2.2pt] (n1.east) to[out=0,in=0,looseness=2.2] node[lbl,right]{\shortstack{0.43\\(0.27)}} (n5.east);
\end{tikzpicture}}
\caption{$\alpha=0.1$}
\label{fig:domD}
\end{subfigure}
\hfill
\begin{subfigure}[b]{0.4\textwidth}
\centering
\resizebox{\textwidth}{!}{%
\begin{tikzpicture}[y=-2.0cm]
  \node[rule] (n1) at (0,0) {$\greWelCost$};
  \node[rule] (n2) at (0,1) {$\greWelCard$};
  \node[rule] (n3) at (0,2) {$\seqPhragmen$};
  \node[rule] (n4) at (0,3) {$\mesCost$};
  \node[rule] (n5) at (0,4) {$\mesCard$};

  \draw[spine, domC, line width=2.2pt] (n1) -- node[lbl,left]{\shortstack{0.37\\(0.37)}} (n2);
  \draw[spine, domA, line width=1.0pt] (n2) -- node[lbl,left]{\shortstack{0.07\\(0.67)}} (n3);
  \draw[spine, domB, line width=1.6pt] (n3) -- node[lbl,left]{\shortstack{0.13\\(0.45)}} (n4);
  \draw[spine, domB, line width=1.6pt] (n4) -- node[lbl,left]{\shortstack{0.18\\(0.65)}} (n5);
    
  \draw[spine, domC, line width=2.2pt]
        (n1.east) to[out=0,in=0,looseness=1.3]
        node[lbl,right]{\shortstack{0.38\\(0.38)}} (n3.east);

  \draw[spine, domB, line width=1.6pt]
        (n2.east) to[out=0,in=0,looseness=1.3]
        node[lbl,right]{\shortstack{0.50\\(0.42)}} (n4.east);
    
  \draw[spine, domD, line width=2.8pt]
        (n3.east) to[out=0,in=0,looseness=1.3]
        node[lbl,right]{\shortstack{0.50\\(0.48)}} (n5.east);
    
  \draw[spine, domC, line width=2.2pt]
        (n1.east) to[out=0,in=0,looseness=1.75]
        node[lbl,right]{\shortstack{0.31\\(0.53)}} (n4.east);
    
  \draw[spine, domD, line width=2.8pt]
        (n2.east) to[out=0,in=0,looseness=1.75]
        node[lbl,right]{\shortstack{0.50\\(0.44)}} (n5.east);
    
  \draw[spine, domC, line width=2.2pt]
        (n1.east) to[out=0,in=0,looseness=2.2]
        node[lbl,right]{\shortstack{0.45\\(0.39)}} (n5.east);
\end{tikzpicture}}
\caption{$\alpha=0.52$}
\label{fig:domAFix}
\end{subfigure}
\hfill
\begin{subfigure}[b]{0.4\textwidth}
\centering
\resizebox{\textwidth}{!}{%
\begin{tikzpicture}[y=-2.0cm]
  \node[rule] (n1) at (0,0) {$\mesCost$};
  \node[rule] (n2) at (0,1) {$\greWelCost$};
  \node[rule] (n3) at (0,2) {$\greWelCard$};
  \node[rule] (n4) at (0,3) {$\seqPhragmen$};
  \node[rule] (n5) at (0,4) {$\mesCard$};

  \draw[spine, domA, line width=1.0pt] (n1) -- node[lbl,left]{\shortstack{0.03\\(0.33)}} (n2);
  \draw[spine, domC, line width=2.2pt] (n2) -- node[lbl,left]{\shortstack{0.33\\(0.51)}} (n3);
  \draw[spine, domB, line width=1.6pt] (n3) -- node[lbl,left]{\shortstack{0.22\\(0.64)}} (n4);
  \draw[spine, domB, line width=1.6pt] (n4) -- node[lbl,left]{\shortstack{0.19\\(0.75)}} (n5);

  \draw[spine, domA, line width=1.0pt] (n1.east) to[out=0,in=0,looseness=1.3] node[lbl,right]{\shortstack{0.05\\(0.30)}} (n3.east);
  \draw[spine, domC, line width=2.2pt] (n2.east) to[out=0,in=0,looseness=1.3] node[lbl,right]{\shortstack{0.43\\(0.55)}} (n4.east);
  \draw[spine, domC, line width=2.2pt] (n3.east) to[out=0,in=0,looseness=1.3] node[lbl,right]{\shortstack{0.42\\(0.50)}} (n5.east);
  \draw[spine, domB, line width=1.6pt] (n1.east) to[out=0,in=0,looseness=1.75] node[lbl,right]{\shortstack{0.25\\(0.50)}} (n4.east);
  \draw[spine, domC, line width=2.2pt] (n2.east) to[out=0,in=0,looseness=1.75] node[lbl,right]{\shortstack{0.44\\(0.50)}} (n5.east);
  \draw[spine, domC, line width=2.2pt] (n1.east) to[out=0,in=0,looseness=2.2] node[lbl,right]{\shortstack{0.35\\(0.64)}} (n5.east);
\end{tikzpicture}}
\caption{$\alpha=1$}
\label{fig:domB}
\end{subfigure}

\caption{Dominance tournaments across the four settings. Edge colors and widths encode $dom(\pbRule_A,\pbRule_B)-dom(\pbRule_B,\pbRule_A)$, with $dom(\pbRule_A,\pbRule_B)$ being the mean number of projects for which $\pbRule_A$ dominates $\pbRule_B$ in the given setting (e.g. for $\alpha =0$, the mean number of times $\greWelCard$ dominates $\seqPhragmen$ is $0.21$ higher than vice versa). The mean number of incomparabilities is given in brackets for each edge.}
\label{fig:dom-all}
\end{figure}
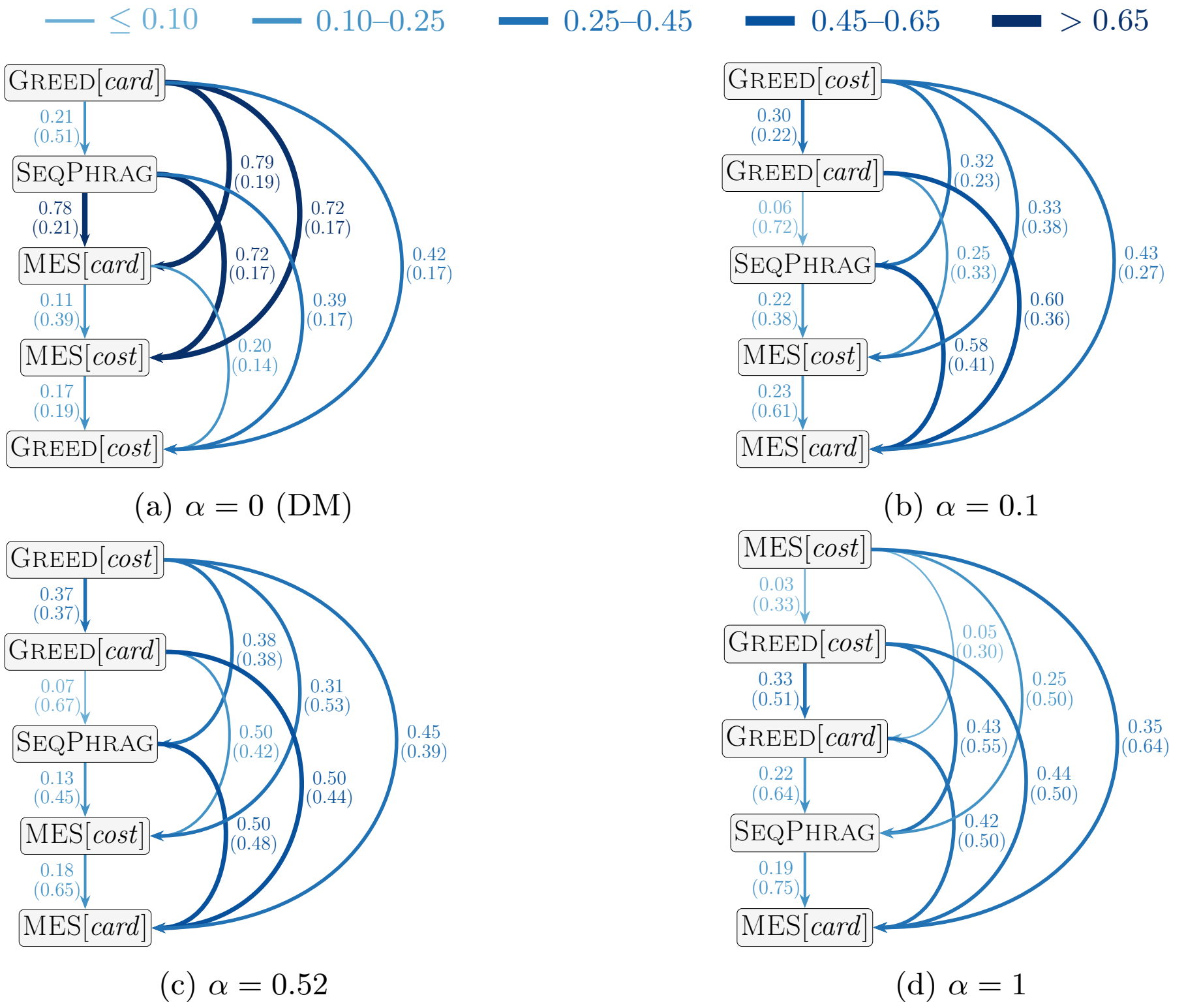

Here we ask:
\textit{how \textit{frequently}, across projects and instances, does the cost acceptance set of one rule dominate that of another?} To this end, for every instance $\instancename$ and pair of rules $\pbRule_1$ and $\pbRule_2$, we compute
\begin{multline*}
    d(\pbRule_1, \pbRule_2,\instancename) := |\{p \in P \mid \mathcal{C}^{\alpha}_{\pbRule_1}(p) \vartriangleleft \mathcal{C}^{\alpha}_{\pbRule_2}(p)\}|\cdot \nicefrac{1}{|P|},
\end{multline*} 
i.e., how frequently the cost acceptance set of $p$ under $\pbRule_{1}$ dominates the cost acceptance set of $p$ under $\pbRule_2$ according to the Gärdenfors' Extension.
To establish significance, we once again test for every pair of rules where $\pbRule_1$ dominates $\pbRule_2$ more often than conversely, i.e., we test that $Y(\instancename,\pbRule_1,\pbRule_2) = d(\pbRule_1,\pbRule_2,\instancename) - d(\pbRule_1, \pbRule_2,\instancename)$ is larger $0$ at significance level $5\%$ and conclude that all pairwise comparisons are significant, apart from the frequency difference of $\mesCost$ and $\greWelCost$ in the 1-FWDM setting.

We report our results in Figure~\ref{fig:dom-all}, which visualizes---for each $\alpha$-level and all rule pairs---the difference of the mean numbers of pairwise rule domination.
All four tournament graphs are perfectly acyclical and thus
allow us to totally order the rules in terms of dominance. This is 
particularly surprising as cost acceptance sets are frequently incomparable according to
the conservative Gärdenfors' extension.

We first note that the relative order of $\greWelCard$, $\seqPhragmen$ and 
$\mesCard$ remains the same in all our settings. 
Moreover, both $\alpha = 1$ and $\alpha = 0$ lead to a partition of the 
rules according to the satisfaction function that they are based on (treating
 $\seqPhragmen$ as a rule based on $\satCard$).
In the DM setting, the $\satCard$ based rules dominate the $\satCost$
based rules, while for 1-FWDM this is reversed. 
This, again, is expected: Under 1-FWDM, raising the cost of a project---and thus its approvals---makes 
a project more likely to be selected by our $\satCost$-based rule, while it does not provide any benefits under $\satCard$. By contrast, for DM, any project can be selected by a $\satCard$-based rule if 
we decrease its cost enough, while unpopular projects remain unselected under $\satCost$ even at a low cost.

For $\alpha \in \{0.1, 0.52\}$, we see a different partition:
Both greedy rules dominate all of our proportional rules. 
This follows from priceability: voters pay for approved projects out of their own share of the budget. Under MES this share is capped at $b/n$, so $p$ can be selected only if $c(p)/|N(p)| \le b/n$, whereas the greedy rules are limited only by the total budget. Raising a project's cost leaves its cost per supporter unchanged at $\alpha = 1$ but increases it for every $\alpha < 1$, so the cap binds only at intermediate $\alpha$ --- which is why the greedy rules dominate the proportional ones there but not at $\alpha = 1$.

Within the same rule, we again see that $\satCost$-based variants dominate 
$\satCard$-based ones, caused by the same effect as we have seen for 1-FWDM. 

Finally, we note that for the same satisfaction function, the greedy rules generally dominate MES more often than vice versa, which aligns well
with the intuitive assumption that greedy rules tend to favor more expensive 
projects. The two exceptions are 
$\mesCost$ and $\greWelCost$ under 1-FWDM and DM, though the former is not significant.
To further understand this effect, it is important to investigate what form domination takes when it occurs.

\subsubsection{Magnitude of dominance}

\bgroup
\def\arraystretch{1.2} 
\setlength{\tabcolsep}{4pt} 

\begin{table}
\centering

\begin{tabular}{>{\centering\arraybackslash}m{1.9cm}cc|cc|cc}
& \multicolumn{2}{c}{$\alpha=1$}
& \multicolumn{2}{c}{$\alpha=0.52$}
& \multicolumn{2}{c}{$\alpha=0.1$} \\
\cmidrule(lr){2-3}\cmidrule(lr){4-5}\cmidrule(lr){6-7}
& $\satCost$ & $\satCard$
& $\satCost$ & $\satCard$
& $\satCost$ & $\satCard$ \\
\shortstack[c]{$\greedy$ dom.\\$\mes$}
& \cca{66} 0.66 & \cca{21} 0.21
& \cca{56} 0.56 & \cca{17} 0.17
& \cca{57} 0.57 & \cca{14} 0.14 \\[-0.4ex]
\shortstack[c]{$\mes$ dom.\\$\greedy$}
& \cca{0} 0.00 & \cca{3} 0.03
& \cca{2} 0.02 & \cca{3} 0.03
& \cca{4} 0.04 & \cca{2} 0.02 \\
\end{tabular}
\caption{Magnitude of dominance conditional on one rule dominating the other for the different $\alpha$-settings.}
\label{tab:magDom}
\end{table}
\egroup

Intuitively, proportional rules should give more projects a chance of receiving some funding, while greedy 
rules should fund the most popular projects even if they are very costly. To validate this intuition,
we ask: \textit{When a rule's cost acceptance set dominates that of another rule, \textbf{by how much} does it dominate?}
Formally, for each ordered pair of rules $\pbRule_1$ and $\pbRule_2$, we define $Y(I,\pbRule_1,\pbRule_2)$ as
\begin{equation*}
    \avg_{\left\{p \in P \mid \mathcal{C}^{\alpha}_{\pbRule_1}(p) \vartriangleleft \mathcal{C}^{\alpha}_{\pbRule_2}(p)\right\}}\ \frac{\max\left(\mathcal{C}^{\alpha}_{\pbRule_1}(p)\right) - \max\left(\mathcal{C}^{\alpha}_{\pbRule_2}(p)\right)}{\budget}.
\end{equation*}
While in general a comparison between the maximal values of two cost acceptance sets is of limited significance because
of non-monotonicity, once we know that one set dominates the other, the comparison becomes meaningful. 
For this, we focus on the relationship we are most interested in, that between $\mes$ and $\greedy$ for the same 
satisfaction function. 

We present the results in Table~\ref{tab:magDom}. Again, all pairwise differences are significant. 
We see that, in the cases where $\greedy$ dominates, it funds projects for a significantly higher maximal cost than
$\mes$, while $\mes$ only increases the maximal funding by a very modest amount, validating our intuition.

\subsection{Discussion}

We can now answer the question posed at the beginning of the section: Are the differences between average selected cost of projects we see in practice caused by the rules cost-sensitivity, or are they caused by the higher popularity of expensive projects?

First, we observe that $\satCard$-based rules dominate $\satCost$-based consistently if costs and approvals are not linked ($\alpha = 0$), but even a small positive correlation between costs and approvals ($\alpha = 0.1$) means that $\satCost$ based rules 
tend to select projects at higher prices. In this sense, $\satCost$ based rules favor more popular projects, not more expensive projects.

Secondly, we see that while this effect is clearly visible for $\greWelCost$ at all tested $\alpha$ values, $\mesCost$ favors popular projects only if their higher price is fully justified by the number of approvals they receive ($\alpha=1$).
This explains the large difference between $\greWelCost$ and $\mesCost$ in practice, where the relationship between cost and approvals is often below direct proportionality. Thus, the studied proportional rules may disincentivize project proposers from increasing the scope of their project if the potential increase in popularity is not fully making up for the additional cost.

Finally, we have seen that, independent of $\alpha$, popular projects can receive much higher amounts of funding 
under $\greWelCost$ than under $\mesCost$, potentially incentivizing proposers of popular projects to highly increase the scope of their 
project, even if this does not provide any additional benefit in terms of popularity.

\section{Conclusion}

Whether selecting cheaper or more expensive projects is desirable depends on the context. Smaller projects are often easier to implement swiftly and successfully, an important advantage because failures to implement winning projects have been linked to the failure of PB programs. On the other hand, larger projects may produce more visible changes in the city, raising citizens' awareness of PB, whose absence is another common cause of failure \cite{DPPS24,wampler22rise}. Our results show that the choice of voting rule can systematically shape this trade-off.

Additionally, our results identify the voting rule---including both its satisfaction function and its proportionality mechanism---as a systematic determinant of the incentives created by project discounting. Some rule--satisfaction pairs reliably reward cheaper formulations; under others, the benefit of discounting depends on which supporters are lost or how the project is packaged, and a proposer may instead benefit from maintaining a more expensive or bundled proposal. These results provide the rule-side foundations of a broader theory of endogenous project design. Coupled with a strategic behavioral model of proposers, they could predict how proposers choose a project's price, scope, and granularity in response to the downstream voting rule, and how these choices in turn reshape the resulting PB allocation.

\bibliographystyle{plainnat}
\bibliography{literature.bib}

\appendix

\section{Omitted Proofs}\label{app:omitted-proofs}

\allDM*

\begin{proof}
    We start by considering $\greWelCost$. This rule selects projects by ordering them w.r.t. $|\app(p)|$. Given an instance $\namedinstance$, a profile $\profile$ and a project $p^\star \in \greWelCost(\instancename, \profile)$, discounting $p^\star$ s.t. $\varcost(p^\star) < \cost(p^\star)$ does not change its position in the ordering. Since $p^\star$ continues to be affordable given $\varcost(p^\star) < \cost(p^\star)$, and everything else does not vary, $p^\star$ must still win after the discount.

    The result for $\greWelCard$ was shown by \citet{talmon2019framework}.

    Next, we consider $\mesSat{\satisfaction}$, where the $\satisfaction(\{p\})$ only depends on $\cost(p)$ and
    \[\cost(p) < \cost(p') \implies \nicefrac{\satisfaction(\{p\})}{\cost(p)} \geq \nicefrac{\satisfaction(\{p'\})}{\cost(p')}.\]
    Consider two instances $\namedinstance$ and $\varinstancename = \langle {\projects, \varcost, b} \rangle$ such that
    for some distinguished project $p^\star \in \projects$, we have $\cost(p^\star) > \varcost(p^\star)$, $\cost(p)=\varcost(p)$ for all
    $p \in \projects \setminus \{p^\star\}$ and $p^\star \in \mesSat{\satisfaction}(\instancename,\profile)$.
    Further, let $r$ be the round of the MES execution in which $p^\star$ is picked. In the following, $\varsat$ refers to $\satisfaction$ w.r.t. $\varinstancename$ and $\varprofile$.

    Let us consider which projects $\mesSat{\satisfaction}$ picks sequentially when run on $\varinstancename$.
    We claim that for every round $r' \leq r$, either $p^\star$ has been picked before round $r'$, $p^\star$ is picked, or
    the project that is picked in round $r'$ when running MES on $\instancename$ is picked.
    Assume that we are in a round $r'$ such that the claim holds for all previous rounds and that 
    $p^\star$ has not been picked so far. Then, since the satisfaction yielded by a project only depends on its cost, it follows for all projects $p \neq p^\star$ that they 
    are $\mesAfford$-affordable for the same $\mesAfford$ in $\instancename$ and $\varinstancename$. 
    Moreover, let $\mesAfford_\instancename$ be the minimal $\mesAfford$ for which $p^\star$ is affordable
    in round $r'$ for instance $\instancename$. First, observe that,
    by our assumption, $\varcost(p^\star) < \cost(p^\star)$ implies
	\[\varsat(\{p^\star\}) \geq \frac{\varcost(p^\star)}{\cost(p^\star)} \satisfaction(\{p^\star\}).\]
    Now, we note that
    \begin{multline*}
        \sum_{i \in \voters} \min(\nicefrac{\budget}{n} - \ell_i(\pi), \mesAfford \cdot \varsat(\ballot_i\cap\{p^\star\})) \geq\\
        \sum_{i \in \voters} \min\bigg(\frac{\varcost(p^\star)}{\cost(p^\star)}(\nicefrac{\budget}{n} - \ell_i(\pi)),\\
        \frac{\varcost(p^\star)}{\cost(p^\star)}\cdot\mesAfford\cdot \satisfaction(\ballot_i\cap\{p^\star\})\bigg) \geq\\
        \frac{\varcost(p^\star)}{\cost(p^\star)}\sum_{i \in \voters} \min(\nicefrac{\budget}{n} - \ell_i(\pi),\mesAfford\cdot \satisfaction(\ballot_i\cap\{p^\star\})) \geq\\
        \frac{\varcost(p^\star)}{\cost(p^\star)} \cost(p^\star) = \varcost(p^\star)
    \end{multline*}
    Therefore, $p^\star$ is at least $\mesAfford_\instancename$-affordable
    in round $r'$ under $\varinstancename$.
    As all other projects are affordable for the same $\mesAfford$ as under $\instancename$,
    either $p^\star$ is picked or the same project as in $\instancename$ is picked.

    Finally, we turn to $\seqPhragmen$. Consider a profile $\profile$. Moreover, consider instances $\namedinstance$ and $\varinstancename=\langle \projects,\,\varcost, \budget \rangle$ such that $\varinstancename$ is obtained from $\instancename$ by discounting some project $p^\star\in\seqPhragmen(\instancename, \profile)$. We shall prove $p^\star\in\seqPhragmen(\varinstancename, \profile)$. In the sequel, let $\ell_i$ and $\tilde{\ell}_i$ indicate the loads for voter $i\in\voters$ when computing $\seqPhragmen(\instancename, \profile)$ and $\seqPhragmen(\varinstancename, \profile)$, respectively.

    Let $r$ be the round in which $p^\star$ is selected when computing $\seqPhragmen(\instancename, \profile)$. If $\seqPhragmen(\varinstancename, \profile)$ selects $p^\star$ in some round $r^\prime<r$, the proof is complete. Hence, assume the opposite holds. Since the cost and approvals of any other project do not change, it follows that before round $r$ the same partial outcome is selected in both instances; let us call that $\pi$. Moreover, again before round $r$, we must have $\ell_i(\pi) = \tilde{\ell}_i(\pi)$ for all $i\in\voters$. Thus, we get
    \begin{multline*}
        \ell^\star(\pi, p^\star) = \frac{\cost(p^\star)+\sum_{i\in\app(p^\star)}\ell_i(\pi)}{|\app(p^\star)|} > \\
        \frac{\varcost(p^\star)+\sum_{i\in\app(p^\star)}\ell_i(\pi)}{|\app(p^\star)|} = \tilde{\ell}^\star(\pi, p^\star)
    \end{multline*}
    and $\ell^\star(\pi, p)=\tilde{\ell}^\star(\pi, p)$ for all $p\in P\setminus(\pi\cup\{p^\star\})$. Since $p^\star$ was selected in this round for $\seqPhragmen(\instancename, \profile)$, this implies that $p^\star$ (and only $p^\star$) minimizes $\tilde{\ell}^\star(\pi, \cdot)$.
    Hence, $p^\star$ is selected in this round for $\seqPhragmen(\varinstancename, \profile)$, completing the proof.
\end{proof}

\allAlphaFWDM*

\begin{proof}
     We start with $\greWelCost$. Recall that this rule selects projects by ordering them w.r.t. $|\app(p)|$. Assume and $n>\nicefrac{2}{\alpha}$.
     
     Consider an instance $\instance$, profile $\profile$ and two projects $p_1,\,p_2\in \projects$ such that for all $p\in \projects$ we have $\cost(p)=\nicefrac{b}{(m-1)}$, for all $p\in \projects\setminus\{p_2\}$ we have $|\app(p)|=n$, and $|\app(p_2)|=n-1$. Here, $\greWelCost$ selects $\projects\setminus\{p_2\}$ (and thus $p_1$). Next, consider an instance $\varinstance$ and profile $\varprofile$ where $|\varapp(p_1)|=|\app(p_1)|-2$. Observe that $n>\nicefrac{2}{\alpha}$ implies
    \[\varcost(p_1) = \frac{\cost(p_1) \cdot (\varapp(p_1) - (1-\alpha)\app(p_1))}{\alpha \app(p_1)} >0. \]
    Moreover, for any $p\in \projects\setminus\{p_1\}$ we have $\varapp(p)=\app(p)$ and $\varcost(p)=\cost(p)$. Here, $\greWelCost$ selects $\projects\setminus\{p_1\}$, violating fixed-worthiness discount monotonicity.\\

    Next, consider $\greWelCard$, which selects projects by ordering them w.r.t. $\nicefrac{|\app(p)|}{\cost(p)}$. Consider an instance $\namedinstance$, profile $\profile$ and a project $p^\star \in \projects$ such that $p^\star\in\greWelCard(\instancename,\profile)$. Furthermore, consider a variant instance $\varinstance$ and profile $\varprofile$ where $|\varapp(p^\star)| < |\app(p^\star)|$ and
    \[\varcost(p^\star) = \frac{\cost(p^\star) \cdot (\varapp(p^\star) - (1-\alpha)\app(p^\star))}{\alpha \app(p^\star)} >0, \]
    while for any $p\in \projects\setminus\{p^\star\}$ we have $\varapp(p)=\app(p)$ and $\varcost(p)=\cost(p)$.

    Since the approvals-to-cost ratio of no project in $\projects\setminus\{p^\star\}$ differs from the original to the variant elections, the ordering with which $\greWelCard$ considers projects in $P\setminus\{p^\star\}$ remains the same. Moreover, one can check that 
\[        \frac{|\varapp(p^\star)|}{\varcost(p^\star)} = \frac{\frac{\varcost(p^\star)}{\cost(p^\star)}|\app(p^\star)| \cdot \alpha + (1-\alpha)|\app(p^\star)|}{\varcost(p^\star)} \geq \frac{|\app(p^\star)|}{\cost(p^\star)}
  \]
    holds if $\alpha\leq1$. 
    Therefore, $\greWelCard$ will only ever try to include $p^\star$ either at its original point in the order, or even earlier. Given that $\varcost(p^\star) < \cost(p^\star)$, it follows that $p^\star\in\greWelCard(\varinstancename,\varprofile)$.\\

Consider now $\mesCost$. Assume $n > 1 + \nicefrac{2}{\alpha}$. Consider an instance $\namedinstance$ with $\projects = \{p_1,\,p_2\}$, $\cost(p_1) = \budget$, and $\cost(p_2) = \budget - \nicefrac{\budget}{n}$. Fix a profile $\profile$ as well. We assume that $|\app(p_1)| = n$ and $|\app(p_2)| = n-1$. 

	Observe that, in the first round, $\mesCost$ chooses the first project $p^\star$ that $\greWelCost$ would choose on the same input, provided that $\nicefrac{b}{n}\cdot|\app(p^\star)|  \geq \cost(p^\star)$. Indeed, in the first round any project $p$ with $\nicefrac{b}{n} \cdot |\app(p)| \geq \cost(p)$ is minimally affordable with contribution $\nicefrac{1}{|\app(p)|}$, and thus project $p^\star$ with maximal $|\app(p^\star)|$ is selected. Hence, since $|\app(p_1)| > |\app(p_2)|$ and $\cost(p_1)=\budget$, the outcome is $\{p_1\}$.

    Now consider the modified instance where $|\varapp(p_1)| = |\app(p_1)| - 2$.
	Observe that $|\varapp(p_2)|  =  |\app(p_2)| > |\varapp(p_1)|$, hence $p_2$ is selected in the first round. Then, the remaining budget is $\nicefrac{b}{n}$. However, since $n>1+\nicefrac{2}{\alpha}$,
    \[\varcost(p_1) = \frac{\cost(p_1) \cdot (\varapp(p_1) - (1-\alpha)\app(p_1))}{\alpha \app(p_1)} >\nicefrac{b}{n}.\]
    Hence, the rule terminates without selecting $p_1$, and this holds independently of which voters stop approving of $p_1$.\\

Consider $\mesCard$. Let us first show that $\mesCard$ does not satisfy $\alpha$-FWDM in
the worst case.

    Let $n>\nicefrac{1}{\alpha}$ and pick an arbitrarily large natural number $h$. There are $h$ ``small'' projects $p_1,\ldots,p_h$ each costing $\nicefrac{b(n-1)}{nh}$. Moreover, there is a large project $p^\star$ costing $\nicefrac{b}{n}$. Finally, there is a dummy project $d$ costing $b$. The first $n-1$ voters approve all projects except $d$. The last voter, $n$, approves only $d$ and $p^\star$. We claim that $\mesCard$ selects, among other projects, $p^\star$. Clearly, $d$ can never be selected. Moreover, voter $n$ has enough budget to afford $p^\star$ by herself, and approves no other projects (besides $d$). Hence, $p^\star$ will be eventually selected.
    
    Now, we modify the instance as follows. Assume that voter $n$ stops approving of $p^\star$. Then, 
    \[\varcost(p^\star) = \frac{\cost(p^\star) \cdot (\varapp(p^\star) - (1-\alpha)\app(p^\star))}{\alpha \app(p^\star)} >0 \]
    holds as $n>\nicefrac{1}{\alpha}$. Moreover, since the $\varcost(p^\star)$ is positive, we can find an $h$ large enough such that $\varcost(p^\star) > \nicefrac{b(n-1)}{nh}$. Therefore, $\mesCard$ will pick all the small projects before picking $p^\star$. Indeed, any $p_i$ and $p^\star$ have the same supporters, but the former is cheaper; hence, it is easy to see that $\mesCard$ will pick $p_i$ over $p^\star$. Moreover, after all the small projects are funded, the voters in $[n-1]$ have no budget left. Hence, $p^\star$ is not funded, and this witnesses a violation of $\alpha$-FWDM.\\

We now turn to the best case.
	Consider a profile $\profile$ and instance $\namedinstance$. Moreover, consider $\varprofile$ and $\varinstancename=\langle \projects,\,\varcost, \budget \rangle$ obtained from $\instancename$ by discounting some project $p^\star\in\mesCard(\instancename, \profile)$ and accordingly decreasing $|\varapp(p^\star)|$. Let $d=|\app(p^\star)|-|\varapp(p^\star)|$ be the number of voters that must stop approving of $p^\star$.

    In particular, let $r$ be the round in which $p^\star$ is selected when computing $\mesCard(\instancename, \profile)$ and let $\ell^r_i$ indicate the load of voter $i\in\voters$ before the execution of round $r$. Let $\boldsymbol{s}$ be the vector denoting $\app(p^\star)$ sorted in decreasing order of $\ell^r_i$. In other words, for all $i,j\in\app(p^\star)$ with $i<j$, we have $\{s_i,s_j\}\subseteq\app(p^\star)$ and $\ell^r_{s_i}>\ell^r_{s_j}$. We claim that if $\varapp(p^\star)=\app(p^\star)\setminus\{s_i\colon i\in[d]\}$, then $p^\star\in\mesCard(\varinstancename, \varprofile)$. In the sequel, let $\ell_i$ and $\tilde{\ell}_i$ indicate the loads for voter $i\in\voters$ when computing $\mesCard(\instancename, \profile)$ and $\mesCard(\varinstancename, \varprofile)$, respectively.

    Consider the execution of $\mesCard(\varinstancename, \varprofile)$. If before $r$ we select $p^\star$, then we are done. Hence, assume the opposite holds. Since the cost and approvals of any other project do not change, it follows that before round $r$ the same partial outcome is selected in both instances; let us call that $\pi$. Moreover, again before round $r$, we must have $\ell_i(\pi) = \tilde{\ell}_i(\pi)$ for all $i\in\voters$. Thus, we get $\ell^\star(\pi, p)=\tilde{\ell}^\star(\pi, p)$ for all $p\in P\setminus(\pi\cup\{p^\star\})$.

Assume $p^\star$ was $\mesAfford$-affordable in round $r$ for $\mesCard(\instancename, \profile)$. This means 
\[\sum_{i \in \app(p^\star)} \gamma_i(\pi, \mesAfford, p^\star) = c(p^\star)\]
and thus the average over all $\gamma_i(\pi, \mesAfford, p^\star)$ for $i \in \app(p^\star)$ is $\nicefrac{c(p^\star)}{|\app(p^\star)|}$.
 We observe that for $\mesCard$, the contribution $\gamma_i(\pi, \mesAfford,p^\star)$ 
of a voter approving $p^\star$ is either $\mesAfford \cdot \satisfaction(A_i\cap\{p^\star\}) = \mesAfford$ or $\nicefrac{b}{n} -\ell_i(\pi)$.
Hence, $i < j$ implies $\gamma_{s_i}(\pi, \mesAfford, p^\star) \geq \gamma_{s_j}(\pi, \mesAfford, p^\star)$ and thus the average 
over all $\gamma_i(\pi, \mesAfford, p^\star)$ for $i\in \varapp(p^\star)$ must be at least $\nicefrac{c(p^\star)}{|\app(p^\star)|}$.
This means, given $0<\alpha<1$,
\begin{multline*}
\sum_{i \in \varapp(p^\star)} \gamma_i(\pi, \mesAfford, p^\star) \geq |\varapp(p^\star)|\frac{c(p^\star)}{|\app(p^\star)|} \geq  \\\frac{\cost(p^\star) \cdot (\varapp(p^\star) - (1-\alpha)\app(p^\star))}{\alpha \app(p^\star)}
\end{multline*}
which is exactly the cost of $p^\star$ in $\varinstancename$. Hence, $p^\star$ is $\mesAfford$-affordable in round $r$ for $\mesCard(\varinstancename, \varprofile)$.

    Since $p^\star$ was selected in this round for $\mesCard(\instancename, \profile)$, this implies that no project was $\mesAfford'$-affordable for $\mesAfford' < \mesAfford$. This, together with alphabetical tiebreaking, shows that $p^\star$ is selected in this round for $\mesCard(\varinstancename, \varprofile)$, completing the proof.\\

We conclude with $\seqPhragmen$. Let us first show that $\seqPhragmen$ does not satisfy $\alpha$-fixed-worthiness discount monotonicity in the worst case.

    Let $n>\nicefrac{1}{\alpha}$ and pick an arbitrarily large $h$ that is a multiple of $n$. There are $h$ ``small'' projects $p_1,\ldots,p_h$ each costing $\nicefrac{b}{h}$. Moreover, there is a large project $p^\star$ costing $\nicefrac{b}{n}$. Finally, there is a dummy project $d$ costing $b$. The first $n-1$ voters approve all projects except $d$. The last voter, $n$, approves only $d$ and $p^\star$. We claim that $\seqPhragmen$ eventually selects $p^\star$. First, it is easy to see that $d$ cannot be picked before $p^\star$. Then, suppose towards a contradiction that only small projects are ever picked. Then, after funding exactly $\nicefrac{h(n-1)}{n}$ small projects (notice that this is a natural number), the total amount paid equals $\nicefrac{b(n-1)}{n}$. Therefore, the load for funding the next small project would be $\nicefrac{b(n-1)}{h}+\nicefrac{b}{n}$. In contrast, the load for funding $p^\star$ would be exactly $\nicefrac{b}{n}$. Contradiction: $p^\star$ must be eventually selected.
    
    Now, we modify the instance as follows. Assume that voter $n$ stops approving of $p^\star$. Then, 
    \[\varcost(p^\star) = \frac{\cost(p^\star) \cdot (\varapp(p^\star) - (1-\alpha)\app(p^\star))}{\alpha \app(p^\star)} >0 \]
    holds as $n>\nicefrac{1}{\alpha}$. Moreover, since the $\varcost(p^\star)$ is positive, we can find an $h$ large enough such that $\varcost(p^\star) > \nicefrac{b}{h}$. Hence, since $p^\star$ and the small projects have the same supporters, $\seqPhragmen$ will keep selecting the small projects until it runs out of budget. Hence, $p^\star$ will not be funded, and this witnesses a violation of $\alpha$-FWDM.\\

We now turn to the best case.
    Consider a profile $\profile$ and instance $\namedinstance$. Moreover, consider $\varprofile$ and $\varinstancename=\langle \projects,\,\varcost, \budget \rangle$ obtained from $\instancename$ by discounting some project $p^\star\in\seqPhragmen(\instancename, \profile)$ and accordingly decreasing $|\varapp(p^\star)|$. Let $d=|\app(p^\star)|-|\varapp(p^\star)|$ be the number of voters that must stop approving of $p^\star$.

    In particular, let $r$ be the round in which $p^\star$ is selected when computing $\seqPhragmen(\instancename, \profile)$ and let $\ell^r_i$ indicate the load of voter $i\in\voters$ before the execution of round $r$. Let $\boldsymbol{s}$ be the vector denoting $\app(p^\star)$ sorted in decreasing order of $\ell^r_i$. In other words, for all $i,j\in\app(p^\star)$ with $i<j$, we have $\{s_i,s_j\}\subseteq\app(p^\star)$ and $\ell^r_{s_i}>\ell^r_{s_j}$. We claim that if $\varapp(p^\star)=\app(p^\star)\setminus\{s_i\colon i\in[d]\}$, then $p^\star\in\seqPhragmen(\varinstancename, \varprofile)$. In the sequel, let $\ell_i$ and $\tilde{\ell}_i$ indicate the loads for voter $i\in\voters$ when computing $\seqPhragmen(\instancename, \profile)$ and $\seqPhragmen(\varinstancename, \varprofile)$, respectively.

    Consider the execution of $\seqPhragmen(\varinstancename, \varprofile)$. If before $r$ we select $p^\star$, then we are done. Hence, assume the opposite holds. Since the cost and approvals of any other project do not change, it follows that before round $r$ the same partial outcome is selected in both instances; let us call that $\pi$. Moreover, again before round $r$, we must have $\ell_i(\pi) = \tilde{\ell}_i(\pi)$ for all $i\in\voters$. Thus, we get $\ell^\star(\pi, p)=\tilde{\ell}^\star(\pi, p)$ for all $p\in P\setminus(\pi\cup\{p^\star\})$. Furthermore,
    \begin{multline*}
        \ell^\star(\pi, p^\star) \geq \tilde{\ell}^\star(\pi, p^\star) \iff \\
        \frac{\cost(p^\star)+\sum_{i\in\app(p^\star)}\ell_i(\pi)}{|\app(p^\star)|} \geq
        \frac{\varcost(p^\star)+\sum_{i\in\varapp(p^\star)}\tilde{\ell}_i(\pi)}{|\varapp(p^\star)|} \iff \\
        \frac{\sum_{i\in\app(p^\star)}\ell_i(\pi)}{|\app(p^\star)|} \geq
        \frac{\sum_{i\in\varapp(p^\star)}\ell_i(\pi)}{|\varapp(p^\star)|}.
    \end{multline*}
    The last bi-implication holds because $\nicefrac{\cost(p^\star)}{|\app(p^\star)|}\geq\nicefrac{\varcost(p^\star)}{|\varapp(p^\star)|}$ holds by definition of $\alpha$-FWDM (see the argument above in the case of $\greWelCard$).    
    Moreover, the last inequality holds by construction of $\varapp(p^\star)$: indeed, the average load cannot increase once we remove the $d$-largest loads. Hence, finally, since $p^\star$ was selected in this round for $\seqPhragmen(\instancename, \profile)$, this implies that $p^\star$ minimizes $\tilde{\ell}^\star(\pi, \cdot)$. This, together with alphabetical tiebreaking, shows that $p^\star$ is selected in this round for $\seqPhragmen(\varinstancename, \varprofile)$, completing the proof.
\end{proof}

Note that in the proof above the outcomes picked by $\mesCost$ and \seqPhragmen{} are exhaustive in the respective modified instance. Hence, the failure holds independently of the completion method considered.

\section{Additional Results}\label{app:additional-results}

\subsection{Completion Methods and Discount Monotonicity}

When a completion method is used,
$\mesSat{\satisfaction}$ can fail discount monotonicity. Specifically, we show that if exhaustiveness is achieved via the standard Add1
completion \cite{FFP+23} used in practice,\footnote{See \url{equalshares.net}.} 
$\mesSat{\satisfaction}$ can fail discount monotonicity. We show this for $\mesCost$.
Consider an instance with 100 voters: 99 approve project $p_1$, which requires the whole budget $b = 100$, 51 approve $p_2$ which costs $51$, and only one approves $p_3$ which costs $50$. Then $\mesCost$ selects $\{p_2\}$, an exhaustive outcome. If the cost of $p_2$ is reduced to $50$, however, $\{p_2\}$ is no longer exhaustive. In this case, the Add1 completion raises the budget until $p_1$ becomes affordable for its supporters, leading to $\{p_1\}$ being the final outcome.

\subsection{(Strong) Splitting Monotonicity}\label{sec:split-mon}

DM and $\alpha$-FWDM model project proposers reducing the cost of a project, potentially by reducing its scope and quality. Another way to affect the cost of a project is by splitting it into several smaller projects.
This idea is captured by the next axiom we consider, \textit{strong splitting monotonicity}, which was proposed by \citet{talmon2019framework}.
Given an instance $\namedinstance$ and a project $p^\star\in\projects$, we say that $\varinstancename = \langle \varprojects,\,\varcost,\, \budget \rangle$ \emph{results from splitting $p^\star$ into $P^\star$} in $\instancename$ if (1) $P^\star\cap\projects=\emptyset$, (2) $\varprojects = (\projects\cup P^\star)\setminus\{p^\star\}$, (3) $\varcost(P^\star)=\cost(p^\star)$, and (4) $\cost(p)=\varcost(p)$ for all $p\in\projects\setminus\{p^\star\}$.

\begin{definition}[\textbf{Strong Splitting Monotonicity (SSM)}]\label{def:splittingMono}
    Fix an instance $I$, a project $p^\star$, and any $\varinstancename$ resulting from splitting $p^\star$ into $P^\star$. Fix a profile $\profile$ over $\projects$ and a profile $\varprofile$ over $\varprojects$ obtained by replacing $p^\star$ with $P^\star$ in every $\ballot_i$ with $p^\star\in\ballot_i$.

    $\pbRule$ is \emph{strongly splitting monotonic} if $p^\star\in \pbRule(\instancename,\profile)$ implies $P^\star \subseteq \pbRule(\varinstancename,\varprofile)$.
\end{definition}

Again, we interpret this as a preference for more expensive projects: If a rule fails strong splitting monotonicity, there are cases where we can bundle a set of projects into a larger, more expensive project; this increases the chances of the bundled projects to win, while keeping all else equal.

Similarly to DM and $\alpha$-FWDM, we define a variant of SSM where we take into account the fact that cheaper project might appeal to fewer voters. However, in contrast to $\alpha$-FWDM, we only focus on the constant-worthiness case, meaning that the sub-projects have the same approval-to-cost ratio as the original project. This is analogous to setting $\alpha=1$ in $\alpha$-FWDM.

\begin{definition}[\textbf{Fixed-Worthiness SSM (FWSSM)}]\label{def:fwsm}
     Fix an instance $I$, a project $p^\star$, and any $\varinstancename$ resulting from splitting $p^\star$ into $P^\star$. 
    Fix a profile $\profile$ over $\projects$ and a profile $\varprofile$ over $\varprojects$ such that $\varapp(p)\subseteq\app(p^\star)$ and $\nicefrac{|\varapp(p)|}{\varcost(p)}=\nicefrac{|\app(p^\star)|}{\cost(p^\star)}$ holds for every $p\in P^\star$. Moreover, $\varcost(p)=\cost(p)$ and $\varapp(p)=\app(p)$ holds for every $p\in P\setminus\{p^\star\}$.

    $\pbRule$ is \emph{fixed-worthiness splitting monotonic} if $p^\star\in \pbRule(\instancename,\profile)$ implies $P^\star \subseteq \pbRule(\varinstancename,\varprofile)$.
\end{definition}

Surprisingly, all our proportional rules fail SSM, even without the fixed-worthiness assumption: we see a clear tendency for proportional rules to be more susceptible to non-monotonic behavior that is not necessarily related to cost-sensitivity. Here, a the fundamental path-dependency of $\mes$ and $\seqPhragmen$ is 
shown. In particular, if we split a project, one of the smaller projects might be picked in an earlier round 
than the original project, leading to a completely different outcome.

\begin{restatable}{theorem}{allStrongSplit}[\textbf{SSM}]\label{thm:SSM}
    We find that \cmark $\greWelCost$ and \cmarkstar $\greWelCard$ satisfy SSM, while 
        \xmark $\mesCost$, \xmark $\mesCard$ and \xmark $\seqPhragmen$ fail SSM.
\end{restatable}
The result for $\greWelCard$ was shown by \citet{talmon2019framework}. Furthermore, the result for $\greWelCost$ only holds for well-behaved tiebreaking that picks all
of the split projects in case the original merged project was picked by the 
tiebreaking mechanism.

\begin{proof}
    We start with $\greWelCost$. Fix an instance $\namedinstance$, profile $\profile$ and project $p^\star \in \greWelCost(\instancename, \profile)$. Furthermore, assume that $\langle \varprojects,\,\varcost,\, \budget \rangle$ and $\varprofile$ are obtained by splitting $p^\star$ into $\projects^\star$. Recall that $\greWelCost$ selects projects by ordering them w.r.t. $|\app(p)|$ and that all projects in $P^\star$ retain all approvals from $p^\star$. Hence, we know that $p^\star$ in the original order gets replaced by the set $P^\star$, assuming that every tie-break between $p^\star$ and any $p \in \projects \setminus \{p^\star\}$ analogously works with all projects in $P^\star$. Furthermore, we know that the remaining budget at the point of including $p^\star$ under $\instancename$ is at least $\cost(p^\star)$. Given that $\cost(\projects^\star) = \cost(p^\star)$, there is enough budget to include every project of $\projects^\star$ in the outcome at the point in the order when it is considered. 

    The result for $\greWelCard$ was shown by \citet{talmon2019framework}.
    
Next, consider $\mesCost$.
    Consider $\namedinstance$ with $\projects = \{p_1,p_2,p_3\}$, $\budget=10$, and costs $\cost(p_1)=6$, $\cost(p_2)=3$, and $\cost(p_3)=2$. Moreover, assume that we have 5 voters such that
    $\profile=(\{p_1,p_3\},\,\{p_1\},\,\{p_1,p_2\},\,\{p_1,p_2\},\,\{p_2, p_3\})$. $\mesCost$ here selects first $p_1$ and then $p_2$.

    Consider now $\langle \varprojects,\,\varcost,\, \budget \rangle$ where $p_2$ is replaced by $\{a_1,a_2\}$ with $\varcost(a_1)=\nicefrac{3}{2}$ and $\varcost(a_2)=\nicefrac{3}{2}$. Here, $\mesCost$ still first selects $p_1$ and then either $a_1$ or $a_2$. However, after selecting either of the two, it now selects $p_3$. This (exhaustive) outcome violates strong splitting monotonicity.

Next, we proceed with $\mesCard$.
    Consider $\namedinstance$ with $\projects = \{p_1,\dots, p_{12}\}$, $\budget=100$, and costs $\cost(p_1)= \cost(p_2)= \dots = \cost(p_{10}) = 9$, $\cost(p_{11}) = 10$  and $\cost(p_{12})=11$. Moreover, assume that we have 10 voters such that
voters $1, \dots, 9$ all approve projects $p_1, \dots, p_{10}$, voter 1 additionally approves $p_{11}$,
voters 2 and 3 additionally approve $p_{11}$ and voter 10 only approves $p_{11}$ and $p_{12}$.
Then, $\mesCard$ first selects $p_1, \dots, p_{10}$ and then $p_{11}$.

If we split $p_{11}$ into two projects $a_1$ with $\cost(a_1) =1$ and $a_2$ with $cost(a_2) = 9$,
then $\mesCard$ first selects $a_1$, then 9 projects out of $p_1, \dots, p_{10}$ and finally
$p_{12}$ instead of $a_2$.

We conclude with $\seqPhragmen$.
    Consider $\namedinstance$ with $\projects = \{p_1,\ldots,p_5\}$, $\budget=12$ (for different budgets, every cost can be rescaled accordingly), and costs $\cost(p_1)=1$, $\cost(p_2)=2$, $\cost(p_3)=3$, $\cost(p_4)=4$, and $\cost(p_5)=5$. Moreover, let
    $\profile=(\{p_3, p_4\},\,\{p_1,p_2,p_5\},\,\{p_1,p_3,p_4,p_5\},\,\{p_1,p_2,p_3,p_5\})$. Observe that \seqPhragmen{} here selects only $\{p_1,p_2,p_3,p_4\}$ (irrespectively of the tie-breaking).

    Consider now $\langle \varprojects,\,\varcost,\, \budget \rangle$ where $p_4$ is replaced by $\{a_1,a_2\}$ with $\varcost(a_1)=1$ and $\varcost(a_2)=3$. Here, irrespectively of the tie-breaking, \seqPhragmen{} selects $\{a_1,p_1,p_2,p_3,p_5\}$, which violates strong splitting monotonicity (and is an exhaustive outcome).
\end{proof}

Unsurprisingly, the rules violating SSM also violate FWSSM. Additionally, $\greWelCost$ also fails the axiom: indeed, the sub-projects might have less approvals than the original project, possibly causing the budget to exhaust before all sub-projects are considered. $\greWelCard$, on the other hand, satisfies FWSSM,
showing again that it never incentivizes making projects more expensive.

\begin{restatable}{theorem}{AllFWSSM}[\textbf{FWSSM}]\label{tmh:FWSSM}
    \cmark $\greWelCard$ satisfies FWSSM even in the worst case. On the other hand,  \xmark $\greWelCost$,  \xmark $\mesCost$,  \xmark $\mesCard$, and  \xmark \seqPhragmen{} fail FWSSM even in the best case.
\end{restatable}

\begin{proof}
    To show the claim for $\greWelCard$, the proof is essentially analogous to the proof for $\greWelCard$ of Theorem~\ref{thm:SSM}. Indeed, in both cases the variation in the input does not change the ordering in which the rule considers the projects.
    
    Let us move to the negative results, beginning with $\greWelCost$. Assume $n\geq 3$. Consider an instance $\namedinstance$ with $\projects=\{p_1, p_2\}$, $\cost(p_1) = b$, and $\cost(p_2)= b-\nicefrac{b}{n}$, as well as a profile $\profile$ such that $|\app(p_1)| = n$ and $|\app(p_2)| = n-1$. One can show that $\greWelCost(\instancename, \profile) = \{p_1\}$. Now split $p_1$ into the set $P_1$ at fixed-worthiness such that $|P_1| \geq 3$ and, for every $p \in P_1$, $|\app(p)| \leq n-2$. Under the variant election $\varinstancename$ and $\varprofile$, $p_2 \in \greWelCost(\varinstancename, \varprofile)$. Since $\varcost(P_1) = \budget$ and $\varcost(p_2)>0$, we have $P_1 \not\subseteq \greWelCost(\varinstancename, \varprofile)$.
    
   As discussed in the proof of Theorem~\ref{thm:alphaFWDM}, $\mesCost$ chooses the first project $p^\star$ that $\greWelCost$ would choose on the same input, provided that $|\app(p^\star)| \cdot \nicefrac{b}{n} \geq \cost(p^\star)$. It hence follows from the above counterexample that $\mesCost$ is not fixed-worthiness splitting monotonic. 
    Now, we discuss $\mesCard$. Fix a small enough $\epsilon\in\posReals$. Consider $\namedinstance$ with $\projects = \{p_1,p_2\}$, $\budget=1$, $\cost(p_1)=\epsilon$, and $\cost(p_2)=1-\epsilon$. Moreover, assume that we have two voters with $\ballot_1=\{p_1,p_2\}$ and $\ballot_2=\{p_2\}$. Observe that, here, $\mesCard$ selects $\{p_1, p_2\}$.

	Consider now $\langle \varprojects,\,\varcost,\, \budget \rangle$ where $p_2$ is replaced by $\{a_1,a_2\}$ with $\varcost(a_1)=\varcost(a_2)=\nicefrac{(1-\epsilon)}{2}$ and $\varprofile$ where $|\app(a_1)|=|\app(a_2)|=1$. Here, $\mesCard$ still first selects $p_1$, irrespectively of how the approvals are distributed. However, now the budget of voter~$1$ is $\nicefrac{1}{2}-\epsilon<\nicefrac{(1-\epsilon)}{2}=\varcost(a_1)=\varcost(a_2)$. Hence, either $a_1$ or $a_2$ will not be selected by $\mesCard$, violating fixed-worthiness splitting monotonicity.

    We conclude by discussing \seqPhragmen{}. Consider $\namedinstance$ such that $|\projects|\geq3$, $\cost(f)=(n-2)\nicefrac{5}{12}$, $\cost(p_1)=2$, $\cost(p_2)=1$, and $\cost(p_i)=\budget$ for $4\leq i\leq m$. Fix w.l.o.g. $\budget=2+\nicefrac{5}{12}\cdot(n-2)$ (for different budgets, every cost can be rescaled accordingly). Moreover, let $n\geq 4$ and
    $\profile=(\{f,p_1\},\,\{f,p_1\},\,\{p_1\},\,\{p_2\},\{f\},\ldots,\{f\})$. For ease of presentation, we will discuss the case where $|\projects|=3$ and $n=4$; the construction works analogously for larger parameter values (all the loads stay the same, and no project in $\projects\setminus\{f,p_1,p_2\}$ can ever be selected).

    First of all, observe that \seqPhragmen{} here selects $\{f,p_1\}$ (irrespectively of the tie-breaking). Indeed, in the first round, $f$ has maximal load $\nicefrac{5}{12}$, which is strictly smaller than the maximal load of $p_1$ and $p_2$, namely $\nicefrac{2}{3}$ and $1$. In the second round, $p_1$ and $p_2$ have maximal load $\nicefrac{17}{18}$ and $1$ (respectively); hence $p_1$ is selected, and the computation ends.

    Consider now $\varinstance$ and $\varprofile$ where $p_1$ is split in $a_1$ and $a_2$ with $\varcost(a_1)=\nicefrac{4}{3}$ and $\varcost(a_2)=\nicefrac{2}{3}$. Moreover, $|\varapp(a_1)|=2$ and $|\varapp(a_2)|=1$. In the first round $f$ is still selected. In the second round, $p_2$ has maximal load $1$.

    If $\varapp(a_1)=\varapp(f)$, then the maximal load of $a_1$ is $\nicefrac{13}{12}$, and hence either $a_2$ or $p_2$ are selected. In the former case, the load of $p_2$ is still $1$ in the next round, while the load of $a_1$ can only increase, and hence the computation ends having selected $\{f, a_2, p_2\}$. In the latter case, surely there is not enough budget to select both $a_1$ and $a_2$, and hence we are done. Thus, let $\varapp(a_1)=\{1, 3\}$ (by symmetry of voters~$1$ and $2$, the other case is analogous).

    Suppose that $a_2$ is approved by voter~$1$ or $2$. Then, the loads of $a_1$ and $a_2$ are, respectively, $\nicefrac{7}{8}$ and $\nicefrac{13}{12}$, and $a_1$ is selected. In the next round, the load of $p_2$ is still the same, while the load of $a_2$ can only increase, and hence $p_2$ is picked. The computation ends.

    Finally, suppose $a_2$ is approved by voter~$3$. Then, $a_2$ is selected with load $\nicefrac{2}{3}$. The load of $p_2$ remains $1$, while the load of $a_1$ increases to $\nicefrac{29}{24}$. Hence, $p_2$ is selected, ending the computation and, with it, the proof.
\end{proof}

\emph{Splitting monotonicity} \cite{talmon2019framework} is analogous to strong splitting monotonicity (Definition~\ref{def:splittingMono}), but instead of requiring $P^\star\subseteq\pbRule(\varinstancename,\varprofile)$ we only require $P^\star\cap\pbRule(\varinstancename,\varprofile)\neq\emptyset$. As we explain after the definition of SSM, under our interpretation, the stronger notion is the natural one. Still, for the sake of completeness, we show the following.

\begin{proposition}
   \cmark \seqPhragmen{} satisfies splitting monotonicity.\label{prop:phragmen-weak-split-mon}
\end{proposition}

\begin{proof}
    The proof is essentially analogous to the proof of Theorem~\ref{thm:DM} for $\seqPhragmen$. Suppose $p^\star$ is split into $\projects^\star$ in instance $\instancename$ to obtain $\varinstancename$. If $p^\star$ is selected in round $r$ for $\instancename$, then in $\varinstancename$ we either select some project in $\projects^\star$ before $r$ (and thus are done), or select one of these projects exactly at round $r$. The latter holds because (1) the computation of the rule up to round $r$ must be the same for $\instancename$ and $\varinstancename$ and (2) $\ell^\star(\pi, p^\star)$ is greater or equal than the maximal load of any $p\in\projects^\star$.
\end{proof}

\section{Average Cost and Satisfaction of Selected Projects}\label{app:avg_selected_cost}

For our $397$ PB instances, Table~\ref{tab:avg-sel-cost} shows the average costs of selected projects under the given rules, as well as the average cost satisfaction arising from that selection, both normalized by relevant instance budget limit. Note that once again, we used no completion methods.

\def\arraystretch{1.5}
\def\cca#1{\cellcolor{red!#1!yellow}\ifnum #1>20\color{white}\fi}
\begin{table}
\centering
\begin{tabular}{lccccc}
\toprule
& \multicolumn{2}{c}{$\greedy$} & \multicolumn{2}{c}{$\mes$} & $\seqPhragmen$ \\
[-0.6ex]
\cmidrule(lr){2-3}\cmidrule(lr){4-5}\cmidrule(lr){6-6}
& $\satCost$ & $\satCard$ & $\satCost$ & $\satCard$ & -- \\
[-0.6ex]
\midrule
Avg. cost &\cca{30} 0.20  &     \cca{19} 0.10      &    \cca{10} 0.08   &  \cca{8} 0.07   &      \cca{19} 0.09       \\
Avg. $\satisfaction_{cost}$ &\cca{38} 0.35  &     \cca{28} 0.23      &    \cca{19} 0.18   &  \cca{15} 0.14   &  \cca{28} 0.22    \\
\bottomrule
\end{tabular}
\caption{Average winning costs and cost satisfactions.}
\label{tab:avg-sel-cost}
\end{table}

\section{RANSAC Regression Details}\label{app:regression}

\textbf{Instance filtering.} Starting from $397$ instances, we apply two filters before regression. First, we remove $308$ instances with fewer than $50$ projects, to ensure enough data points for a meaningful per-instance fit, leaving $88$. Second, we remove instances that violate the assumptions underlying linear regression. We check for violations of linearity, constant variance, and independence of errors via scatter plots of predicted cost against residuals, and verify approximate normality of errors via Q-Q plots. This excludes a further $13$ instances (drawn from $3$ cities across multiple years), leaving the $75$ instances used in the main text.

\textbf{Nature of the excluded instances.} The $13$ exclusions typically arise from institutional or structural features of a specific instance rather than a genuine absence of a cost–approval relationship. Two recurring patterns account for most cases: near-identical project costs (leaving too little cost variance to fit a slope), and instance specifics that mechanically distort the relationship, e.g. low approval caps combined with either a skewed cost distribution and/or a very large number of projects. For example, in Wrocław 2017 nearly half of the projects shared the same, maximal cost, while voters could approve at most $2$ projects each. This combination produces many expensive projects with little support, not because expensive projects are unpopular in general, but because the instance's rules leave little room for a project's approval count to track its cost.

\textbf{A weaker-assumption check on the excluded instances.} Since linear regression's assumptions are precisely what the $13$ exclusions violate, we additionally compute the Spearman rank correlation \cite{spearman_rank} between cost and approvals for these instances, which requires no distributional or linearity assumptions. All of the $13$ excluded instances show a positive rank correlation despite failing the linear regression diagnostics, suggesting the exclusion largely reflects the mechanics of fitting a line rather than a breakdown of the underlying positive association. (For all unused instances, including those with a very low number of projects, this is true for $286$ out of $322$.)

\textbf{RANSAC estimation.} Within each of the $75$ retained instances, we fit a linear regression of project cost (independent variable, normalized by budget limit) against number of approvals (dependent variable, normalized by number of voters) using RANSAC~\cite{ransac}, which is robust to the exceptions common in this data. Specifically common are projects with very low approvals regardless of cost, and an outsized frequency of cheap projects. We use a minimum inlier percentage of $50\%$, a residual threshold of $0.05$, and random state $42$.

\textbf{Interpreting slope and fit together.} A slope alone can be misleading without accounting for how well-supported it is. We distinguish three regimes based on the estimated slope, the inlier $R^2$, and the inlier ratio (the fraction of points RANSAC treats as inliers). Absent an externally motivated cutoff for what counts as a "high" slope or "high" $R^2$ in this setting, we define "high" and "low" via a median split on each quantity across our $75$ instances, giving a self-relative rather than an absolute classification:

\begin{itemize}
    \item \textbf{High slope, high $R^2$:} Strong positive relationship supported by most data.
    \item \textbf{High slope, high $R^2$, low inlier ratio:} Strong relationship exists only for a minority of points and is unlikely to generalize.
    \item \textbf{High slope, low $R^2$:} Estimated slope is unstable even among the inliers and does not provide convincing evidence of a linear trend.
\end{itemize}

Figure~\ref{fig:ransac_summary} plots all $75$ instances along these dimensions. Under the median-split thresholds, $12$ instances ($16.0\%$) fall in the strong-and-broad regime, $23$ ($30.7\%$) are strong-but-localized, and $3$ ($4.0\%$) are untrustworthy; the remaining $37$ ($49.3\%$) fall below the median slope and are reported separately, since a below-median slope is a qualitatively different case from an unstable or unsupported one, simply by construction of the median split, roughly half of all instances will always fall in this category regardless of the absolute strength of the underlying relationship. We note this classification is intended to characterize the shape of the evidence across our sample, not to certify an absolute standard of relationship strength.

\textbf{Choice of $\alpha$.} Across the $75$ instances, $74$ show a positive estimated slope, consistent with a positive cost–approval association in the vast majority of cases. The regime breakdown above indicates this sign consistency is a stronger claim about direction than about the strength or generalizability of the relationship within any given instance. Slope magnitudes vary substantially, ranging relatively smoothly between -0.09 and 2. We use the inlier-weighted median slope across these $75$ instances (weights proportional to each instance's number of RANSAC inliers) as one of our four $\alpha$-values in the main text; this gives $\alpha=0.521332$, marked in Figure~\ref{fig:ransac_summary}.

\section{Statistical Approach Details}\label{app:stats-details}

Individual projects cannot be the unit of analysis, as there is no ``distribution''. Therefore, we use hierarchical modeling to handle within-instance dependence between projects, and use \textit{instances} $\{1,\dots,N\}$ as our unit of analysis.

We compute different instance-level statistics $Y(I,\pbRule_1,\pbRule_2)$ and then look at the distribution of this statistics \textit{over instances}, specifically their mean, median and fraction non-zeros.

Next, we test whether the mean of $Y(I,\pbRule_1,\pbRule_2)$ is statistically significantly $> 0$ across instances. To do that, let \[\hat{\mu}:=\frac{1}{N}\sum_{I \in N} Y(I,\pbRule_1,\pbRule_2),\]

which is an estimator for the true statistic of interest $\mu = \mathbb{E}_{i \sim \mathcal{D}}[Y(I,\pbRule_1,\pbRule_2)]$, where $\mathcal{D}$ is the \textit{distribution of instances from which the instances were drawn}. Now, we do a simple $t$-test to test whether $\mu > 0$ using our estimator $\hat{\mu}$, i.e., we test the one-sided hypothesis
\[
H_0:\mu \le 0
\qquad\text{versus}\qquad
H_1:\mu > 0.
\]
 
\textbf{T-test.}
Compute the sample mean and sample standard deviation of $Y(I,\pbRule_1,\pbRule_2)$:
\begin{multline*}
\hat{u} \;:=\; \frac{1}{N}\sum_{I=1}^N Y(I,\pbRule_1,\pbRule_2),\\
\sigma \;:=\; \sqrt{\frac{1}{N-1}\sum_{I=1}^N (Y(I,\pbRule_1,\pbRule_2)-\hat{u})^2 }.
\end{multline*}
The standard error of $\hat{u}$ is
\[
\mathrm{SE}(\hat{u}) \;:=\; \frac{\sigma}{\sqrt{N}}.
\]
Form the one-sample $t$ statistic
\[
t \;:=\; \frac{\hat{\mu} - 0}{\mathrm{SE}(\hat{u})}.
\]
Under $H_0$ and the assumptions listed below, for large $N$ this statistic is approximately distributed as a Student $t$ distribution with $N-1$ degrees of freedom.
Hence the one-sided $p$-value is
\[
p\text{-value} \;=\; 1 - F_{t_{N-1}}(t),
\]
where $F_{t_{N-1}}$ is the CDF of the $t$ distribution with $N-1$ degrees of freedom.
Equivalently, one can report a one-sided $(1-\alpha)$ lower confidence bound:
\[
\text{LCB}_{1-\alpha} \;=\; \hat{u} - t_{N-1,\,1-\alpha}\cdot \mathrm{SE}(\hat{u}),
\]
and conclude $\mu>0$ at level $\alpha$ if $\text{LCB}_{1-\alpha} > 0$.

\subsubsection{Formal assumptions and justification.}
The above test treats $\{Y(I,\pbRule_1,\pbRule_2)\}_{I=1}^N$ as the sample.
Its assumptions are therefore instance-level (not project-level):

\begin{enumerate}
\item \textbf{Well-defined within-instance quantities.}
For each instance $\namedinstance$ and project $p\in P$, the measured project level values are well-defined for $r\in\{\pbRule_1,\pbRule_2\}$, and are computed according to a fixed protocol (including tie-breaking conventions, etc.).

\textit{Justification:} The construction of some project level value is deterministic given an instance and a rule, once the protocol is fixed (or random in a simple and controlled way, if tie-breaking is random). 

\item \textbf{Independence across instances (or weak dependence).}
The instances $\{1,\dots,N\}$ are independent draws from a population of PB instances, or at least exhibit dependence weak enough that a law of large numbers / central limit theorem applies to $\hat{\mu}$.

\textit{Justification:} It is reasonable to regard different PB elections/instances as independent observational units, since each instance arises from a distinct set of voters, projects, and administrative constraints.

\item \textbf{Finite second moment.}
The instance-level effects satisfy $\mathbb{E}[Y(I,\pbRule_1,\pbRule_2)^2] < \infty$, i.e, the variance is bounded.

\textit{Justification:} This is true because the $Y(I,\pbRule_1,\pbRule_2)$ are bounded in $[-1,1]$ (if we scale by $\budget_i$) or bounded by budgets otherwise.

\item \textbf{Arbitrary cross-project dependencies within instance.}
Within an instance, the project-level values may be arbitrarily dependent; the procedure does not require them to be independent.

\textit{Justification:} Projects' thresholds can depend arbitrarily within an instance, because we are dealing with knapsack-like feasibility constraints. By summarizing to $\Delta_I$ and treating instances as the sampling units, we avoid needing any independence or identical-distribution assumptions across projects.
\end{enumerate}

\section{Phantom-based Rules}\label{app:phantoms}

As described in Section~\ref{sec:cost-sets}, given a project $p$, an instance $\namedinstance$, a profile $\profile$, and a rule $\pbRule$, we are interested in the cost-acceptance set of $p$. That is, we are interested in determining for which values of $\cost(p)$ and sets of supporters $\app(p)$ the project $p$ would be selected by $\pbRule$. A naive approach would run $\pbRule$ separately for each variant of $\cost(p)$ and $\app(p)$. To optimize runtime, we propose the following algorithm, which works for rules that compute the allocation sequentially and that keep an internal state that is updated each time a project is selected (for example, the voters' loads for $\mesSat{\satisfaction}$ and \seqPhragmen{}). This includes all the rules we consider.

The algorithm works as follows. We construct a \emph{meta-instance} and \emph{meta-profile} that include a ``phantom'' copy of $p$ for each variant of $\cost(p)$ and $\app(p)$ to investigate. Each copy has the cost and supporters of its corresponding variant. We then execute $\pbRule$ on this meta-input. Whenever a phantom project is selected we take note of the fact that, for its associated cost and supporters, $p$ would be selected. Crucially, phantom projects (including possibly the ``true'' $p$) are not added to the outcome and we do not update the state of the rule (for example, for $\mesSat{\satisfaction}$, we do not update the loads) when such projects are selected---we simply discard them. All regular (excluding $p$) projects are handled as in standard $\pbRule$: we add them to the outcome and then update the state. When the execution completes, the variants of $p$ that would be selected are exactly those whose phantom copy was chosen during the execution.

Algorithm~\ref{alg:phantoms} formalizes this procedure. In its input, we call a \emph{$p$-sequence} any sequence of instance-profile pairs $(\instancename^1, \profile^1),\, \dots,\, (\instancename^\ell, \profile^\ell)$ such that all instances include $p$, and any differences between pairs concern only the cost of $p$ and its approving voters.

\begin{algorithm}[tb]
    \caption{Phantom-based $\pbRule$}
    \label{alg:phantoms}
    \textbf{Input}: A $p$-sequence $(\instancename^1,\profile^1),\,\ldots,\,(\instancename^\ell,\profile^\ell)$ with $\instancename^i=\langle \projects,\,\cost^i,\, \budget \rangle$ and $\profile^i=(\ballot^i_j)_{j\in\voters}$.\\
    \textbf{Parameter}: A rule $\pbRule$.\\
    \textbf{Output}: A binary vector $\boldsymbol{t}\in\{0,\,1\}^\ell$ such that $t_i=1$ if and only if $p$ is selected in $\pbRule(\instancename^i,\profile^i)$.
    \begin{algorithmic}[1] %[1] enables line numbers
        \STATE Construct the instance $\instancename^\star=\langle \projects^\star,\,\cost^\star,\, \budget \rangle$ where $\projects^\star=\projects\setminus\{p\}\cup\{p^1,\ldots,p^\ell\}$ and $\cost^\star(p^i)=\cost^i(p)$ and $\cost^\star(q)=\cost^1(q)$ for $q\in\projects\setminus\{p\}$.
        \STATE Construct the profile $\profile^\star=(A^\star_j)_{j\in\voters}$ such that $p^i\in\ballot^\star_j\iff p\in\ballot^i_j$ and $q\in\ballot^\star_j\iff q\in\ballot^1_j$ for $q\in\projects\setminus\{p\}$.
        \STATE Initialize $\boldsymbol{t}=\boldsymbol{0}$.
        \WHILE{$\pbRule(\instancename^\star,\profile^\star)$ is in execution}
        \STATE Interrupt the execution of $\pbRule(\instancename^\star,\profile^\star)$ when a project $q\in\projects^\star$ is selected.
        \IF {$q=p^i$ for some $i\in[\ell]$}
        \STATE \emph{Do not} add $p^i$ to the outcome.
        \STATE \emph{Do not} update the state.
        \STATE Remove $p^i$ from the available projects.
        \STATE Set $t_i=1$.
        \ELSE
        \STATE Add $q$ to the outcome and update the state as in the standard $\pbRule$.
        \ENDIF
        \STATE Resume the execution of $\pbRule(\instancename^\star,\profile^\star)$.
        \ENDWHILE
        \STATE \textbf{return} $\boldsymbol{t}$.
    \end{algorithmic}
\end{algorithm}

\begin{proposition}
Algorithm~\ref{alg:phantoms} is correct for rules that compute the allocation sequentially using some internal state updated after each selection, such as $\greedySat{\satisfaction}$, $\mesSat{\satisfaction}$ and \seqPhragmen{}. 
\end{proposition}

\begin{proof}[Proof (Sketch)]
During the execution of $\pbRule(\instancename^\star,\profile^\star)$, the selection of some phantom copy $p^i$ never affects neither the state nor the partial outcome. Hence, it cannot influence the selection of any other project (regular or phantom). Conversely, the selection of $p^i$ depends solely on the previous selection of the regular projects (i.e., the state) and the cost and supporters assigned to $p^i$ (which match those of $p$ in $(\instancename^i,\profile^i)$). Therefore, $t_i = 1$ if and only if $p$ would be selected in $\pbRule(\instancename^i,\profile^i)$, as intended.
\end{proof}

\section{Additional figures}\label{sec:plots}

This section includes some further experimental results as well as illustrations.

\begin{figure}[H]
    \centering
    \includegraphics[width=\linewidth]{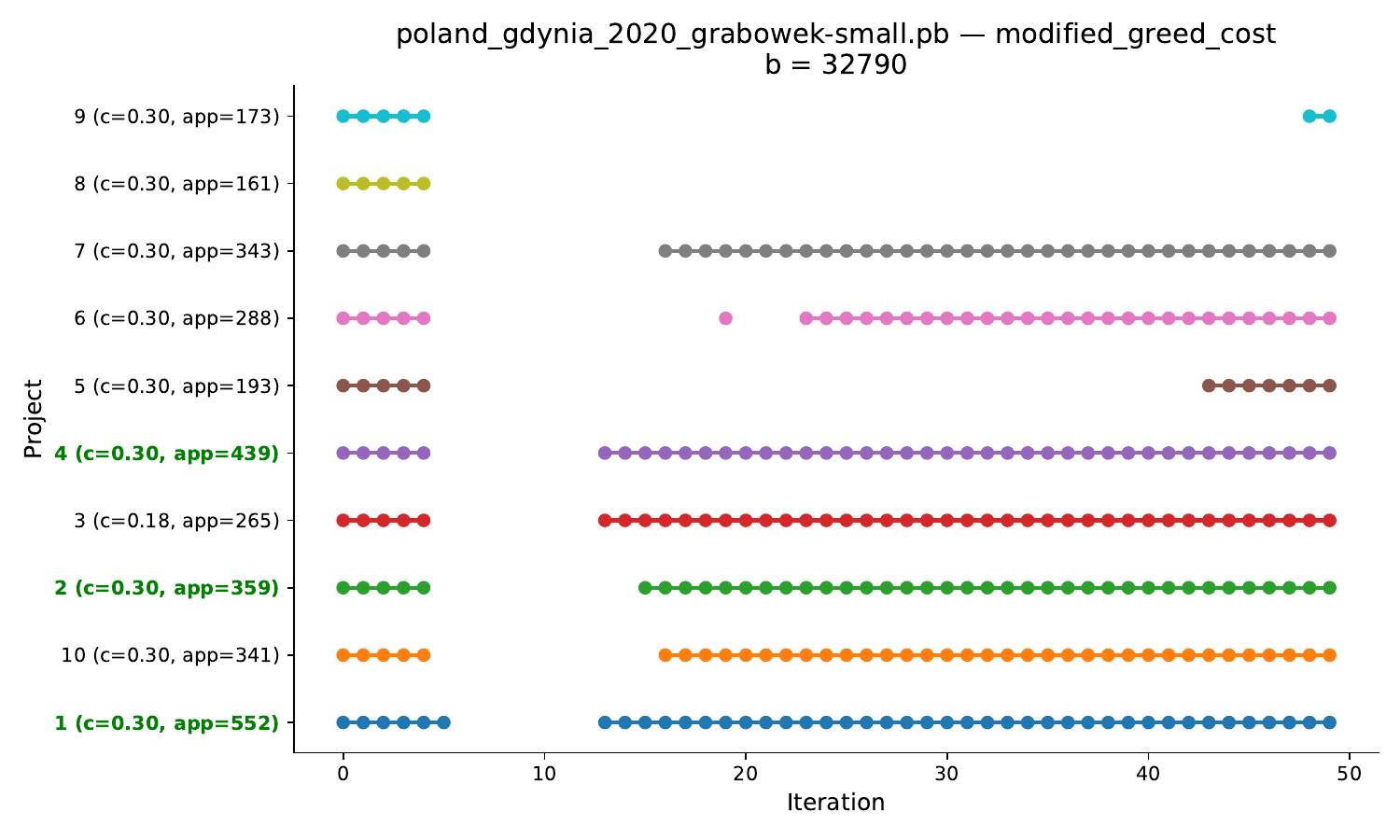}
    \caption{Example winning price points under 1-fixed-worthiness and $\greWelCost$ for projects of poland\_gdynia\_$2021$\_grabowek-small.pb. A dot illustrates that the project is chosen by the rule. The price and approvals increase evenly with each iteration. The original normalized cost and number of approvals can be seen on the left. Originally winning projects are highlighted in green.}
    \label{fig:non_mon_grabowek-small}
\end{figure}

\bgroup
\def\arraystretch{1.5}

\begin{table}
\centering
\begin{tabular}{lm{1.5em}m{1.5em}m{1.5em}m{1.5em}m{1.5em}}
              & \rotatebox{90}{$\greWelCost$} & \rotatebox{90}{$\greWelCard$}          & \rotatebox{90}{$\mesCost$}         & \rotatebox{90}{$\mesCard$}       & \rotatebox{90}{$\seqPhragmen$} \\
$\greWelCost $ & $-$           &   \cca{20} \small{0.20}       &  \cca{32} \small{0.32}    &  \cca{33} \small{0.33}            &  \cca{22} \small{0.22} \\
$\greWelCard $ & \cca{62} \small{0.62} &     $-$               &  \cca{78} \small{0.78}              &  \cca{80} \small{0.80}   &  \cca{35} \small{0.35} \\
$\mesCost    $ & \cca{49} \small{0.49} &     \cca{6} \small{0.06}         &     $-$     &  \cca{25} \small{0.25}   &  \cca{5} \small{0.05} \\
$\mesCard    $ &      \cca{53} \small{0.53}     &     \cca{1} \small{0.01}      &    \cca{36} \small{0.36}   &  $-$             &  \cca{1} \small{0.01} \\
$\seqPhragmen$ &\cca{61} \small{0.61}  &     \cca{14} \small{0.14}      &    \cca{77} \small{0.77}   &  \cca{79} \small{0.79}   &      $-$       \\
\end{tabular}
\caption{Mean number of projects for which row rule dominates column rule in the discount setting. }
\label{tab:domDisc}
\end{table}

\begin{table}
\centering
\begin{tabular}{lcc}
                        & \rotatebox{90}{$\satCost$} & \rotatebox{90}{$\satCard$}  \\
\textsc{MES}[$\satisfaction$] dom.\ \textsc{Greed}[$\satisfaction$]& \cca{5} 0.05 &  \cca{0} 0.00 \\
\textsc{Greed}[$\satisfaction$] dom.\ \textsc{MES}[$\satisfaction$]& \cca{24} 0.24 & \cca{9} 0.09 \\
\end{tabular}
\caption{Mean of the conditional mean maximal feasible cost difference where dominance occurs for discount monotonicity.
Entry in row $X$ and column $Y$ indicates the average difference in highest feasible cost where $X$ dominates $Y$.}
\end{table}
\egroup

\bgroup
\def\arraystretch{1.5}
\begin{table}
\centering
\begin{tabular}{lm{1.5em}m{1.5em}m{1.5em}m{1.5em}m{1.5em}}
              & \rotatebox{90}{$\greWelCost$} & \rotatebox{90}{$\greWelCard$}          & \rotatebox{90}{$\mesCost$}         & \rotatebox{90}{$\mesCard$}       & \rotatebox{90}{$\seqPhragmen$} \\
$\greWelCost $ & $-$           &   \cca{41} \small{0.41}       &  \cca{32} \small{0.32}    &  \cca{47} \small{0.47}            &  \cca{44} \small{0.44} \\
$\greWelCard $ & \cca{8} \small{0.08} &     $-$               &  \cca{32} \small{0.32}              &  \cca{46} \small{0.46}   &  \cca{29} \small{0.29} \\
$\mesCost    $ & \cca{35} \small{0.35} &     \cca{37} \small{0.37}         &     $-$     &  \cca{36} \small{0.36}   &  \cca{37} \small{0.37} \\
$\mesCard    $ &      \cca{3} \small{0.03}     &     \cca{4} \small{0.04}      &    \cca{1} \small{0.01}   &  $-$             &  \cca{3} \small{0.03} \\
$\seqPhragmen$ &\cca{1} \small{0.01}  &     \cca{7} \small{0.07}      &    \cca{12} \small{0.12}   &  \cca{22} \small{0.22}   &      $-$       \\
\end{tabular}
\caption{Mean number of projects for which row rule dominates column rule in the $1$-fixed-worthiness setting. }
\label{tab:domFixed}
\end{table}
\egroup

\bgroup
\def\arraystretch{1.5}
\begin{table}
\centering
\begin{tabular}{lm{1.5em}m{1.5em}m{1.5em}m{1.5em}m{1.5em}}
              & \rotatebox{90}{$\greWelCost$} & \rotatebox{90}{$\greWelCard$}          & \rotatebox{90}{$\mesCost$}         & \rotatebox{90}{$\mesCard$}       & \rotatebox{90}{$\seqPhragmen$} \\
$\greWelCost $ & $-$           &   \cca{50} \small{0.50}       &  \cca{39} \small{0.39}    &  \cca{53} \small{0.53}            &  \cca{50} \small{0.50} \\
$\greWelCard $ & \cca{13} \small{0.13} &     $-$               &  \cca{35} \small{0.35}              &  \cca{53} \small{0.53}   &  \cca{20} \small{0.20} \\
$\mesCost    $ & \cca{8} \small{0.08} &     \cca{22} \small{0.22}         &     $-$     &  \cca{27} \small{0.27}   &  \cca{21} \small{0.21} \\
$\mesCard    $ &      \cca{8} \small{0.08}     &     \cca{3} \small{0.03}      &    \cca{9} \small{0.09}   &  $-$             &  \cca{1} \small{0.01} \\
$\seqPhragmen$ &\cca{12} \small{0.12}  &     \cca{13} \small{0.13}      &    \cca{34} \small{0.34}   &  \cca{51} \small{0.51}   &      $-$       \\
\end{tabular}
\caption{Mean number of projects for which row rule dominates column rule in the $0.52$-fixed worthiness setting. }
\label{tab:domAlpha052}
\end{table}

\bgroup
\def\arraystretch{1.5}
\begin{table}
\centering
\begin{tabular}{lm{1.5em}m{1.5em}m{1.5em}m{1.5em}m{1.5em}}
              & \rotatebox{90}{$\greWelCost$} & \rotatebox{90}{$\greWelCard$}          & \rotatebox{90}{$\mesCost$}         & \rotatebox{90}{$\mesCard$}       & \rotatebox{90}{$\seqPhragmen$} \\
$\greWelCost $ & $-$           &   \cca{54} \small{0.54}       &  \cca{47} \small{0.47}    &  \cca{58} \small{0.58}            &  \cca{54} \small{0.54} \\
$\greWelCard $ & \cca{24} \small{0.24} &     $-$               &  \cca{46} \small{0.46}              &  \cca{62} \small{0.62}   &  \cca{17} \small{0.17} \\
$\mesCost    $ & \cca{14} \small{0.14} &     \cca{21} \small{0.21}         &     $-$     &  \cca{31} \small{0.31}   &  \cca{20} \small{0.20} \\
$\mesCard    $ &      \cca{15} \small{0.15}     &     \cca{2} \small{0.02}      &    \cca{8} \small{0.08}   &  $-$             &  \cca{1} \small{0.01} \\
$\seqPhragmen$ &\cca{22} \small{0.22}  &     \cca{11} \small{0.11}      &    \cca{42} \small{0.42}   &  \cca{59} \small{0.59}   &      $-$       \\
\end{tabular}
\caption{Mean number of projects for which row rule dominates column rule in the $0.1$-fixed worthiness setting. }
\label{tab:domALpha01}
\end{table}
\egroup

\end{document}